\documentclass[%
 aip,
 rsi,
 amsmath,amssymb,
 reprint,%
 floatfix,%
 longbibliography,
]{revtex4-2}

\usepackage[hidelinks]{hyperref}
\usepackage{microtype}
\usepackage{graphicx}
\newcommand{\AIPFullFigureWidth}{6.69in}
\usepackage{amsmath}
\usepackage{braket}
\usepackage{physics}
\usepackage{multirow}
\usepackage{array}
\usepackage{booktabs}
\usepackage{dcolumn}
\usepackage{bm}

\usepackage[utf8]{inputenc}
\usepackage[T1]{fontenc}
\usepackage{mathptmx}
\usepackage{etoolbox}
\newcommand{\AltText}[1]{}
\makeatletter
\def\@email#1#2{%
 \endgroup
 \patchcmd{\titleblock@produce}
  {\frontmatter@RRAPformat}
  {\frontmatter@RRAPformat{\produce@RRAP{*#1\href{mailto:#2}{#2}}}\frontmatter@RRAPformat}
  {}{}
}%
\makeatother

\newcommand{\AIPHalfFigureWidth}{3.33in}
\input{arxiv-layout.tex}

\begin{document}

\title{Quantifying microwave-heating-induced spin-control errors in boron-doped diamond devices}
\author{Masato Koga}
\thanks{These authors contributed equally to this work.}
\affiliation{School of Engineering, Institute of Science Tokyo, 4259 Nagatsuta-cho, Midori-ku, Yokohama,
Kanagawa 226-8501, Japan}

\author{Jinhyeok Chang}
\thanks{These authors contributed equally to this work.}
\affiliation{Center for Quantum Technology,
Korea Institute of Science and Technology, 5 Hwarang-ro 14-gil, Seongbuk-gu, Seoul 02792,
Republic of Korea}

\author{Eikichi Kimura}
\affiliation{School of Engineering, Institute of Science Tokyo, 4259 Nagatsuta-cho, Midori-ku, Yokohama,
Kanagawa 226-8501, Japan}

\author{Eunsang Lee}
\affiliation{Center for Quantum Technology,
Korea Institute of Science and Technology, 5 Hwarang-ro 14-gil, Seongbuk-gu, Seoul 02792,
Republic of Korea}

\author{Masahiro Ohkuma}
\affiliation{School of Engineering, Institute of Science Tokyo, 4259 Nagatsuta-cho, Midori-ku, Yokohama,
Kanagawa 226-8501, Japan}

\author{Ryo Matsumoto}
\affiliation{Research Center for Materials Nanoarchitectonics (MANA),
National Institute for Materials Science,
1-2-1 Sengen, Tsukuba, Ibaraki 305-0047, Japan}

\author{Yoshihiko Takano}
\affiliation{Research Center for Materials Nanoarchitectonics (MANA),
National Institute for Materials Science,
1-2-1 Sengen, Tsukuba, Ibaraki 305-0047, Japan}

\author{Junghyun Lee}
\thanks{junghyuns316@gmail.com}
\affiliation{Center for Quantum Technology,
Korea Institute of Science and Technology, 5 Hwarang-ro 14-gil, Seongbuk-gu, Seoul 02792,
Republic of Korea}

\author{Keigo Arai}
\thanks{arai.k.835f@m.isct.ac.jp}
\affiliation{School of Engineering, Institute of Science Tokyo, 4259 Nagatsuta-cho, Midori-ku, Yokohama,
Kanagawa 226-8501, Japan}

\begin{abstract}
Microwave self-heating in integrated spin-control circuits can
shift spin-resonance frequencies and introduce errors in coherent
quantum operations. Here, we quantify these errors in a
boron-doped diamond (BDD) microwave circuit using a thermal
model constrained by experimental data. Published Ramsey data
acquired under 25 heating conditions constrain the effective
thermal conductance of a one-node model, while new Rabi
measurements reveal waiting-time-dependent changes in the
driven-spin response after microwave loading. Using microwave
powers measured at the antenna input, we calculate the
time-dependent nitrogen-vacancy (NV) resonance shifts and the
resulting reference-relative average gate infidelity by exact
time-ordered spin propagation. The BDD model predicts that
an illustrative error target of $10^{-3}\%$ per operation is
met without additional waiting across the evaluated conditions,
whereas a target of $10^{-4}\%$ requires up to approximately
$0.1~\mu\mathrm{s}$ of waiting for longer pulses. These
predictions extrapolate the published $2$--$10~\mu\mathrm{s}$
Ramsey calibration to sub-microsecond pulses and require
direct experimental validation. The calculated error maps
connect microwave-drive conditions and sequence timing to
coherent-control errors in integrated diamond devices.

\end{abstract}

\maketitle

\section{Introduction}

Nitrogen-vacancy (NV) centers in diamond are promising
solid-state systems for quantum sensing and quantum
information processing because their spin states can be
initialized, coherently manipulated, and optically read
out at room temperature.\cite{Barry2020,Degen2017}
On-chip microwave, optical, and electrical structures
support these capabilities in integrated NV devices.
Advanced electron–nuclear-spin control and Hamiltonian-engineering protocols increasingly demand accurate integrated microwave hardware.
\cite{Zhang2017FrequencyEncoding,Lee2023Chern,IriarteZendoia2025}
As intrinsic spin coherence improves, errors introduced by the control hardware can become a limiting factor in coherent operations. \cite{Balasubramanian2009Ultralong,Ishikawa2012Optical,Ohashi2013Negatively,deLange2010Universal,Shim2012Robust,Rembold2020Introduction}

One such hardware-induced error mechanism is microwave self-heating,
which produces time-dependent shifts in the NV resonance frequency
and corresponding detuning-dependent phase and rotation errors.
Because these shifts depend on microwave-drive conditions and sequence timing,
their impact on coherent operations cannot be assessed from temperature rise alone.
In particular, systematic coherent errors may accumulate during repeated
operations,\cite{Bartling2025,Vetter2024} motivating a quantitative connection
between microwave loading, sequence timing, and spin-control errors.

A platform for evaluating these heating-related control errors
is boron-doped diamond (BDD), because conductive microwave
structures can be fabricated directly within diamond-based devices.\cite{Takano2005,Ohkuma2026}
A recent extension of the BDD--NV platform incorporated
a BDD microwave antenna and thermometer for cryogenic
wide-field quantum sensing.\cite{Ohkuma2026Cryogenic}
Although boron doping reduces thermal conductivity
relative to undoped diamond, BDD retains useful
heat-transport properties for integrated device
applications.\cite{Williams2018}
In these BDD structures, microwave dissipation
can generate Joule heating and a time-dependent
NV resonance-frequency shift.
The magnitude of this shift depends on the applied
microwave power, pulse duration, waiting time, duty cycle,
and repetition history.
This dependence on operating conditions limits the
ability of a single pre-calibration to compensate for
the resulting shift.

Previous studies have characterized microwave-induced
heating in NV-diamond devices, including a BDD-based
device, and investigated the temperature dependence of
NV spin-resonance frequencies.
\cite{Ohkuma2026,Wang2022MicrowaveHeating,Acosta2010}
These studies establish the physical basis of thermally
induced detuning but do not directly translate
experimentally controllable microwave-drive conditions
and sequence timing into estimates of fidelity-relevant
coherent errors.

To address this gap, we establish a measurement-constrained
framework for translating microwave-induced heating into
sequence-dependent NV spin-control errors.
The framework combines antenna-input incident-power characterization,
a one-node reduced-order thermal model, and time-ordered spin-state evolution.
The thermal response is constrained by the published 5-by-5
Ramsey dataset,\cite{Ohkuma2026} while the present Rabi
data provide a complementary phenomenological diagnostic
of changes in the driven-spin response after microwave loading.
The Ramsey-constrained thermal response is then converted
into time-dependent NV detuning, which is incorporated
into the spin-state evolution to calculate exact
reference-relative average gate infidelity.
The resulting model-dependent design maps identify drive-and-wait conditions relevant to illustrative engineering targets.
These predictions extend the microsecond-scale Ramsey
calibration to sub-microsecond pulses and require direct
experimental validation.

\section{Measurement concept, protocols, and reduced-order evaluation}

\begin{figure*}[p]
    \centering
    \includegraphics[
        width=\AIPFullFigureWidth,
        keepaspectratio
    ]{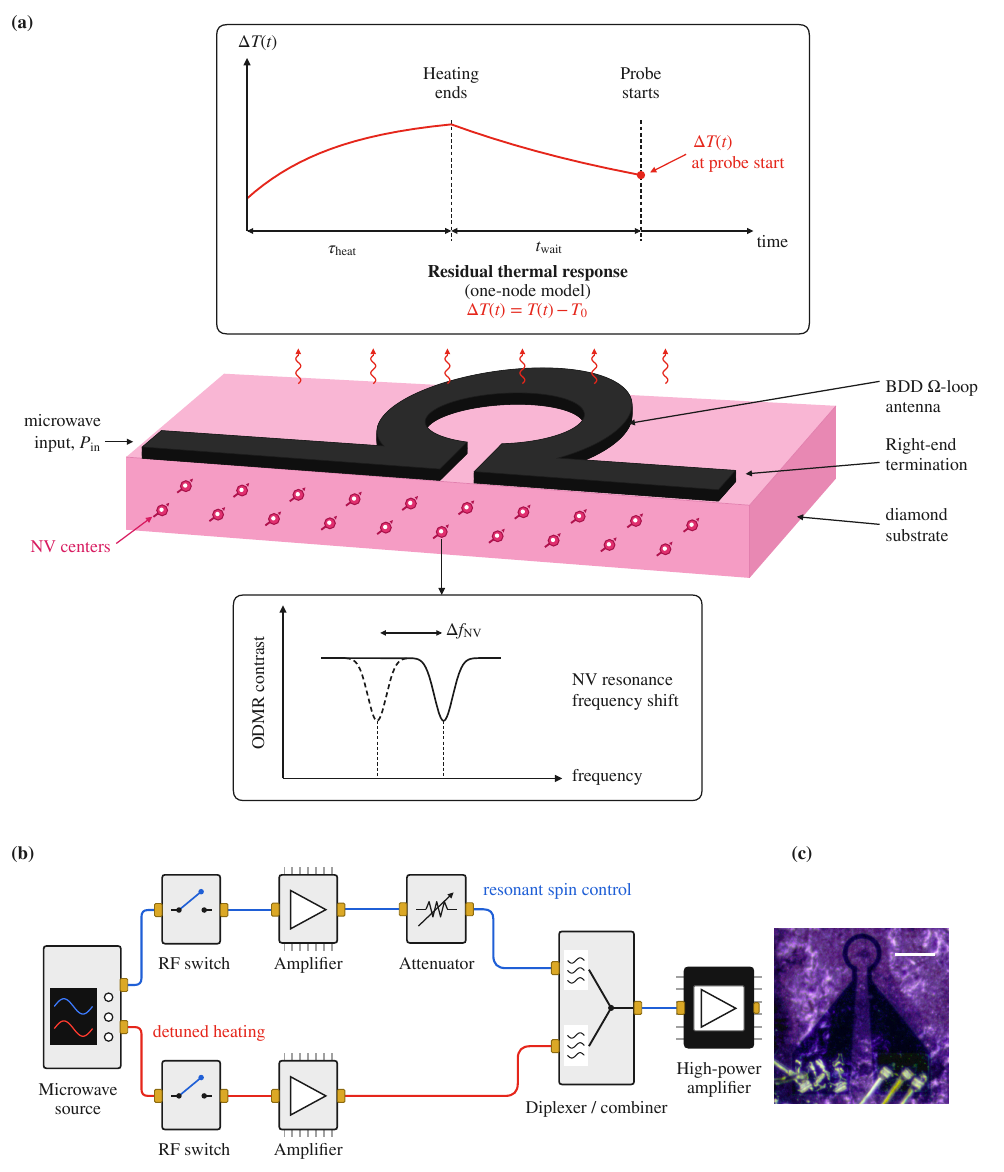}
    
    \caption{
    Physical principle and experimental implementation of the
    thermal-error diagnostic framework.
    (a) Microwave heating of the BDD antenna produces a residual
    temperature rise after the heating pulse, shifting the NV
    resonance frequency at the beginning of the subsequent probe.
    (b) Dual-channel microwave delivery system.
    Channel 1 generates resonant pulses for Ramsey and Rabi
    measurements, whereas Channel 2 generates frequency-detuned
    pulses for controlled microwave heating.
    The two channels are independently switched and amplified
    before being combined and passed through a common amplifier
    to the same on-chip BDD antenna.
    (c) Optical micrograph of the fabricated BDD $\Omega$-loop
    antenna. The scale bar represents $200~\mu\mathrm{m}$.
    }

    \AltText{Three-panel figure describing the experimental platform
    and microwave-induced thermal detuning.
    Panel (a) illustrates the residual temperature rise following
    microwave heating of the BDD antenna and the resulting
    NV resonance-frequency shift.
    Panel (b) shows two independently switched and amplified
    microwave channels combined and delivered to the BDD antenna
    through a common high-power amplifier.
    Panel (c) shows an optical micrograph of the BDD omega-loop
    antenna with a 200-micrometer scale bar.}

    \label{fig:physical_platform_overview}
\end{figure*}

The measurement and control sequences considered here consist
of frequency-detuned microwave heating followed by resonant
spin manipulation.
We denote the heating-pulse duration by $\tau_{\mathrm{heat}}$,
the subsequent control-pulse duration by $\tau_{\mathrm{ctrl}}$,
and the nominal resonant $\pi$-pulse duration at a given power
setting by $\tau_{\pi}^{\mathrm{nom}}$.
In the comparative thermal-error maps, both pulses are assigned
the nominal $\pi$-pulse duration
($\tau_{\mathrm{heat}} = \tau_{\mathrm{ctrl}} = \tau_{\pi}^{\mathrm{nom}}$).
For the Rabi measurements, the probe duration $\tau$ is swept
independently.

\subsection{Experimental implementation and microwave delivery}

As illustrated in Fig.~\ref{fig:physical_platform_overview}(a),
microwave dissipation in the BDD circuit generates
a residual temperature rise that can shift the NV
resonance frequency at the onset of a subsequent
spin probe. Ramsey
measurements quantify the resulting Ramsey-visible resonance shift, whereas Rabi
measurements provide a complementary diagnostic of heat-related distortions in the
driven-spin response.

To implement these measurements, we used the dual-channel microwave delivery
system and the fabricated BDD $\Omega$-loop antenna shown in
Figs.~\ref{fig:physical_platform_overview}(b) and
\ref{fig:physical_platform_overview}(c), respectively.
The antenna was the BDD1 $\Omega$-loop device reported by Ohkuma et
al.~\cite{Ohkuma2026}, consisting of a BDD structure patterned on a diamond
substrate. The BDD exhibited metallic conduction, with a nominal boron concentration
of $3\times10^{21}~\mathrm{cm}^{-3}$ as reported for the same BDD1 device. The electrical calculations use a linear approximation
to the temperature-dependent BDD resistivity previously
reported for the same device
(Sec.~S2.B of the Supplementary Material).

The dual-channel microwave delivery system was driven by a two-channel
arbitrary waveform generator (Tektronix AWG70002A).
Channel~1 generated the resonant $\pi/2$ and $\pi$ pulses used for
Ramsey and Rabi measurements, whereas Channel~2 generated
frequency-detuned pulses for controlled thermal loading.
Both channels were independently switched and amplified before
signal combination.
A 4-dB attenuator was placed in Channel~1 after its channel-specific
amplifier to compensate for differences in amplifier gain and approximately
equalize the gains of the resonant-control and detuned-heating paths
before signal combination.
The combined signal then passed through a common high-power
Mini-Circuits ZHL-16W-43-S+ amplifier downstream of the diplexer/combiner
before being delivered to the BDD antenna
(Fig.~\ref{fig:physical_platform_overview}(b)).

The Channel~2 carrier frequency was set to 3.05~GHz, 50~MHz above the
3.00~GHz NV spin-control frequency, to reduce direct resonant excitation.
The input-port power-acceptance fractions at these two frequencies differed
by approximately 3.8\%, indicating similar microwave-power acceptance under
the resonant and detuned conditions
(Sec.~S1 and Fig.~S1).

\subsection{Measurement protocols}

\subsubsection{Ramsey measurement for time-dependent thermal-response diagnosis}
\label{subsec:ramsey_protocol}

\begin{figure*}[!t]
    \centering

    \includegraphics[width=\AIPFullFigureWidth]
    {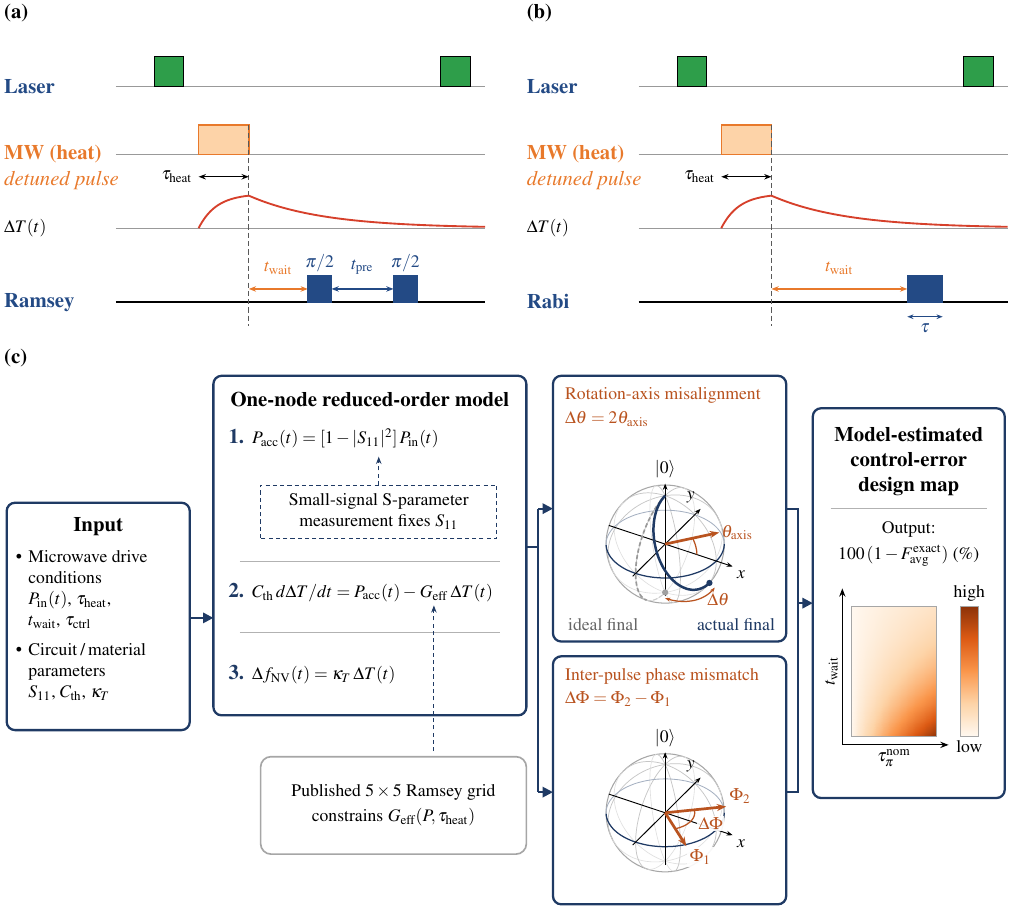}

    \caption{
    Measurement protocols and reduced-order evaluation framework for microwave-induced
thermal errors. (a) Ramsey sequence following a frequency-detuned heating pulse and a
controlled waiting interval. (b) Rabi sequence with an independently swept probe
duration. (c) Evaluation framework linking accepted microwave power, one-node thermal dynamics, time-dependent NV resonance shifts, and coherent spin evolution to model-predicted gate errors.}
    \AltText{Three-panel illustration of the measurement protocols and evaluation
framework. Panel (a) shows a frequency-detuned heating pulse,
    a waiting interval, and a Ramsey probe. Panel (b) shows the corresponding heating and
waiting intervals followed by a Rabi probe with a swept duration. Panel (c) traces
the analysis from measured accepted microwave power through the one-node thermal
response and NV-frequency shift to reference-relative control-error maps.}
    \label{fig:measurement_and_evaluation_workflow}
\end{figure*}

Ramsey interferometry served as the primary quantitative diagnostic of residual
thermal detuning following microwave loading.
In this protocol, the frequency-detuned heating pulse was followed by a
controlled waiting interval $t_{\mathrm{wait}}$ and a Channel~1 Ramsey sequence
with a swept free-precession time $t_{\mathrm{pre}}$
(Fig.~\ref{fig:measurement_and_evaluation_workflow}(a)).

The Ramsey data were analyzed using the following multicomponent
stretched-exponential model:
\begin{equation}
\begin{aligned}
C(t_{\mathrm{pre}})&=C_0+
\exp\!\left[-\left(\frac{t_{\mathrm{pre}}}{T_2^*}\right)^p\right]
\sum_{j=1}^{N}\left[a_j\cos\vartheta_j+b_j\sin\vartheta_j\right],\\
\vartheta_j&=2\pi(f_j^{(0)}+\Delta f_{\mathrm{Ram}})t_{\mathrm{pre}}.
\end{aligned}
\end{equation}
Here, $C_0$ is the signal offset, $T_2^*$ is the effective Ramsey decay time,
$N=1$--3 is selected using the Bayesian information criterion applied to the
no-heating trace, $p$ is the stretched-exponential exponent, and $a_j$, $b_j$, and
$f_j^{(0)}$ denote the component amplitudes and baseline frequencies, respectively.
The heated trace shares the selected baseline components and is fitted using a common
Ramsey frequency shift, $\Delta f_{\mathrm{Ram}}$. The resulting window-averaged
shift estimator is defined as $
\Delta f_{\mathrm{Ram}}
=
f_{\mathrm{Ram}}^{\mathrm{heat}}
-
f_{\mathrm{Ram}}^{\mathrm{ref}},
$
where $f_{\mathrm{Ram}}^{\mathrm{heat}}$ and
$f_{\mathrm{Ram}}^{\mathrm{ref}}$ are the fitted Ramsey frequencies with
and without microwave thermal loading, respectively
(see Sec.~S5 for the fitting procedure and its
window-dependence analysis).

The extracted $\Delta f_{\mathrm{Ram}}$ was examined at selected heating-pulse
durations $\tau_{\mathrm{heat}}$ and waiting times $t_{\mathrm{wait}}$.
Varying $\tau_{\mathrm{heat}}$ probed the buildup of the residual thermal
perturbation under different microwave-loading conditions, whereas varying
$t_{\mathrm{wait}}$ probed its relaxation.
Across these conditions, $\Delta f_{\mathrm{Ram}}$ represents an effective,
Ramsey-visible frequency shift associated with the local NV ensemble.

\subsubsection{Rabi protocol for driven-response diagnosis}
\label{subsec:rabi_protocol}

Rabi measurements provided a complementary diagnostic of heat-related distortions in
the driven NV-spin response. For the heated Rabi measurements, Channel~2 delivered a
frequency-detuned heating pulse with input power $P_{\mathrm{in}}$ and duration
$\tau_{\mathrm{heat}}$. After a waiting interval $t_{\mathrm{wait}}$, Channel~1
applied a resonant control pulse whose duration $\tau$ was swept to obtain the Rabi
oscillation (Fig.~\ref{fig:measurement_and_evaluation_workflow}(b)).

The measured Rabi traces were fitted using the 
damped-oscillation model
\begin{equation}
P_{\mathrm{e}}(\tau)
=
\frac{1}{2}
\frac{\Omega_{\mathrm{R}}^2}
{\Omega_{\mathrm{R}}^2+\Delta_{\mathrm{Rabi}}^2}
\left[
1-
\exp\left(
-\frac{\tau}{T_{\mathrm{Rabi}}}
\right)
\cos\left(
\Omega_{\mathrm{eff}}\tau
\right)
\right],
\label{eq:rabi_population}
\end{equation}
where $P_{\mathrm{e}}$ is the excited-state population,
$\Omega_{\mathrm{R}}$ is the on-resonance Rabi angular frequency,
$\Delta_{\mathrm{Rabi}}$ is the detuning,
$T_{\mathrm{Rabi}}$ is the effective envelope-decay time,
and $\Omega_{\mathrm{eff}}$ is the fitted oscillation
angular frequency.

The fitted Rabi response serves as a phenomenological
diagnostic of changes in the driven-spin response.
It can be influenced by direct off-resonant excitation,
microwave-amplitude variations, pulse transients, decoherence,
fitting correlations, and ensemble inhomogeneity.
The Rabi measurements were therefore not used to independently
calibrate the intrinsic thermal detuning or establish the
absolute numerical scale of the thermal-error map
(Secs.~S3.C and S3.D).

\subsection{Reduced-order thermal-error evaluation framework}

We use the accepted microwave power to calculate the
NV-relevant temperature response and obtain the corresponding
spin-control propagators by exact time-ordered evolution
(Fig.~\ref{fig:measurement_and_evaluation_workflow}(c)).

\subsubsection{Microwave loading and thermal-response calibration}

For the present measurements, $P_{\mathrm{in}}$
denotes the incident microwave power measured
immediately before the BDD antenna.
The accepted microwave power is defined as
$P_{\mathrm{acc}}(t) =
[1-|S_{11}|^2]P_{\mathrm{in}}(t)$.
At the detuned heating frequency of 3.05~GHz,
the measured reflection level
$20\log_{10}|S_{11}|=-6.50$~dB corresponds to
an accepted-power fraction of
$1-|S_{11}|^2=0.776$.
The accepted microwave power $P_{\mathrm{acc}}(t)$ drives the one-node
thermal response described by
\begin{equation}
C_{\mathrm{th}}\frac{d\Delta T(t)}{dt}
=P_{\mathrm{acc}}(t)-G_{\mathrm{eff}}\Delta T(t),
\label{eq:thermal_model}
\end{equation}
where $\Delta T=T-T_0$, $T_0=293.5~\mathrm{K}$ (20.3~$^{\circ}$C), and
$G_{\mathrm{eff}}$ is the effective conductance parameter of the one-node
reduced-order model.
The heat capacity is fixed at
$C_{\mathrm{th}} = 1.93 \times 10^{-8}$~J/K,
with its nominal geometric scale assessed in Sec.~S3.A.
The thermal relaxation coordinate,
$\tau_{\mathrm{th}}=C_{\mathrm{th}}/G_{\mathrm{eff}}$, is derived from the model and
introduces no additional fit parameter.

The effective thermal response is constrained using the published
25-point Ramsey frequency-shift grid for the BDD device reported by
Ohkuma et al.~\cite{Ohkuma2026}.
For a constant heating pulse, the corresponding model-predicted
mean Ramsey-visible response is
$\mu_{\mathrm{Ram}}(P,\tau_{\mathrm{heat}}) =|\kappa_T|[\eta_{\mathrm{acc}}
P/G_{\mathrm{eff}}]
\{1-\exp[-G_{\mathrm{eff}}\tau_{\mathrm{heat}}/C_{\mathrm{th}}]\}$,
where $P$ denotes the microwave power reported
in the published Ramsey data,
$\eta_{\mathrm{acc}}\equiv
1-|S_{11}|^2=0.776$ at 3.05~GHz,
and $\kappa_T=-0.0742$~MHz/K.
This model-predicted mean is nonnegative, whereas the measured
$\Delta f_{\mathrm{Ram}}$ retains its sign in the fit.
The 25 Ramsey shifts were fitted globally using alternative
functional forms of $G_{\mathrm{eff}}(P,\tau_{\mathrm{heat}})$,
with model selection based on AICc and leave-one-condition-out
weighted RMSE (Sec.~S6.B).

For the present short-pulse calculations, a separate microwave-power
schedule is constructed from the four antenna-input incident-power
measurements summarized in Table~S1 of the Supplementary Material.
These measurements correspond to approximately 2.41, 0.874, 0.0917,
and 0.0496~W for nominal pulse durations of 50, 82, 200, and
300~ns, respectively.
The resulting four-point schedule is interpolated piecewise linearly
in log--log coordinates between these points and extrapolated using
the adjacent endpoint slopes for durations of 45--50 and 300--350~ns.

The evaluated pulse durations (45--350~ns) are all shorter than those in
the published Ramsey calibration (2--10~$\mu\mathrm{s}$). The powers
associated with the 200 and 300~ns pulses also fall below the power range
of that calibration. The short-pulse calculations therefore rely on
extrapolation of the selected thermal-response model. The present
200~ns Ramsey traces were excluded from parameter estimation and used
only for a qualitative comparison with the extrapolated response
(Sec.~S6.C and Fig.~S8).

\subsubsection{Thermal response to spin-control dynamics}

The modeled instantaneous NV resonance-frequency shift is defined as
$\Delta f_{\mathrm{NV}}(t)=\kappa_T\Delta T(t)$.
Unlike the window-averaged Ramsey fit estimator
$\Delta f_{\mathrm{Ram}}$, the instantaneous shift
$\Delta f_{\mathrm{NV}}(t)$ enters the driven dynamics
of the target NV-spin transition through the effective
two-level Hamiltonian
\begin{equation}
\hat{H}_{\mathrm{eff}}(t)
=
\frac{\hbar}{2}
\left[
\Omega_{\mathrm{R}}\sigma_x
+
\Delta(t)\sigma_z
\right],
\label{eq:Heff_min}
\end{equation}
where $\Omega_{\mathrm{R}}$ is the resonant Rabi angular frequency and
$\Delta(t)=2\pi\Delta f_{\mathrm{NV}}(t)$ is the thermally induced
detuning.

This detuning tilts the effective rotation axis by
$\theta_{\mathrm{axis}}(t)
=\arctan[|\Delta(t)|/\Omega_{\mathrm{R}}]$, resulting in an
axis-misalignment error of
$\Delta\theta(t)=2\theta_{\mathrm{axis}}(t)$.
For the inter-pulse phase comparison, the same detuning is
expressed during the $i$th control pulse as
$\Delta_i(t)\equiv2\pi\Delta f_{\mathrm{NV},i}(t)$.
The phase accumulated during this pulse is
$\Phi_i=\int_{0}^{\tau_{\mathrm{ctrl}}}\Delta_i(t)\,dt$.
The difference between the two accumulated phases defines
the inter-pulse phase mismatch,
$\Delta\Phi=\Phi_2-\Phi_1$.
Here, $\Phi_1$ is evaluated for a 3.00~GHz
control pulse starting from the measured
293.5~K reference state, whereas $\Phi_2$
is evaluated for the same control pulse
following a 3.05~GHz heating pulse
and the subsequent waiting interval.

\subsubsection{Gate-level error evaluation}

Beyond the rotation-axis and phase diagnostics, the reference
and heated control propagators are obtained from their
corresponding Hamiltonians as
$U_j=\mathcal{T}\exp[-(i/\hbar)\int H_j(t)\,dt]$, where
$j\in\{\mathrm{ref},\mathrm{hot}\}$.
Their comparison provides the basis for the reference-relative
gate-fidelity calculation, with the numerical implementation
and convergence tests given in Sec.~S3.E.

These propagators define the exact reference-relative
single-qubit average gate fidelity as
$F_{\mathrm{avg}}^{\mathrm{exact}}=
(|\mathrm{Tr}(U_{\mathrm{ref}}^{\dagger}U_{\mathrm{hot}})|^2+2)/6$
\cite{Nielsen2002AverageGateFidelity}.
The reference-relative infidelity is reported as
$100(1-F_{\mathrm{avg}}^{\mathrm{exact}})$,
so $10^{-3}\%$ and $10^{-4}\%$ correspond to
dimensionless values $10^{-5}$ and $10^{-6}$, respectively.

\section{Results and Discussion}

\subsection{Ramsey-constrained thermal response}

\begin{figure*}[ht]
    \centering
    \includegraphics[width=\AIPFullFigureWidth]
    {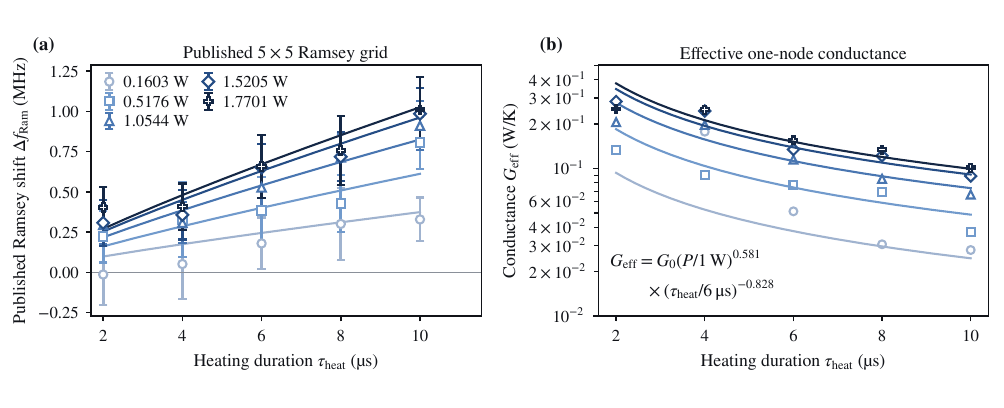}
    \caption{Published-grid constraint on the one-node reduced-order model.
    (a) Twenty-five reported BDD Ramsey shifts measured at five power levels and five
heating durations. Vertical bars indicate the reported 95\% half-widths, and the curves
show the selected global fit. (b) Positive solutions for $G_{\mathrm{eff}}$ inferred
from the observation model and the selected separable power-law response surface. The
observation model yields no positive solution for $G_{\mathrm{eff}}$ for the negative
noisy shift, but this observation remains included in the global fit. $G_{\mathrm{eff}}$
is an effective conductance parameter of the one-node reduced-order model, not the
actual device conductance.}
    \AltText{Two-panel calibration figure. Panel (a) compares 25 published
    Ramsey shifts measured at five power levels and five heating durations with the
selected global one-node fit. Panel (b) shows the positive effective conductance
values inferred from the observation model and the selected separable power-law
surface. One negative noisy shift has no positive pointwise conductance solution but
remains included in the global fit.}
    \label{fig:ramsey_common_shift}
\end{figure*}

Across the 25 published Ramsey measurement conditions,
the observed NV-frequency shifts generally increase with
microwave power and heating duration
(Fig.~\ref{fig:ramsey_common_shift}(a)).
The selected global fit captures these trends within the
one-node Ramsey observation model.
The separable power-law model selected using the criteria
described in Sec.~II.C.1 represents the fitted Ramsey
response through an effective-conductance surface
(Fig.~\ref{fig:ramsey_common_shift}(b)).
The inferred $G_{\mathrm{eff}}$
increases with microwave power and decreases with heating duration.
The fitted dependence is
$G_{\mathrm{eff}}(P,\tau_{\mathrm{heat}})
=G_0(P/1\,\mathrm{W})^{b_P}
(\tau_{\mathrm{heat}}/6\,\mu\mathrm{s})^{b_t}$,
with $G_0=0.1090$~W/K, $b_P=0.5807$, and $b_t=-0.8277$.
This fitted surface supplies the Ramsey-constrained thermal input for the
subsequent control-error calculations.

The fitted $G_{\mathrm{eff}}$ incorporates unresolved power
partition, distributed BDD--diamond heat transport, and the
Ramsey observation functional.
It is inferred from the 25 published FFT-derived frequency
shifts rather than raw Ramsey waveforms and is not a direct
measurement of physical conductance.
The negative exponent $b_t$ describes an empirical dependence
on heating duration, not a physical conductance that decreases
with time.
The fitted Ramsey fringe frequency characterizes the
ensemble-averaged response rather than the full detuning
distribution.
Because the underlying distribution affects both the
free-precession envelope and the fitted frequency, the
inferred shift can depend on the observation window and
fitting procedure (Sec.~S8).

The fixed $C_{\mathrm{th}}$ is consistent with an estimate
based on the BDD geometry and room-temperature material
properties.
It gives an order-of-magnitude heat-capacity scale rather
than a calorimetric measurement or the heat capacity of
the entire device.
The transmitted power reported in the published Ramsey
study is assumed to correspond to the antenna-input incident
power $P_{\mathrm{in}}$ defined in Sec.~II.C.1.
Power-dependent matching or loss not resolved by small-signal
$S_{11}$ remains implicit in the fitted thermal response.

\subsection{Heating-induced Rabi response}

\begin{figure*}[!tbp]
    \centering
    \includegraphics[width=\AIPFullFigureWidth]
    {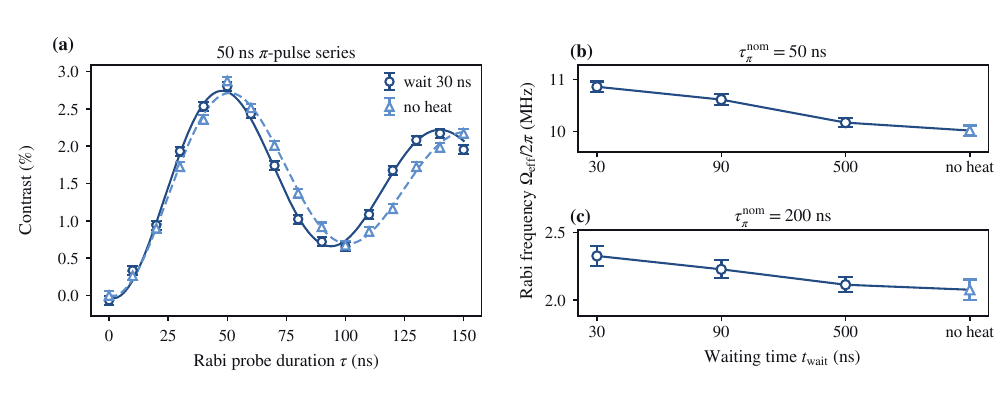}

    \caption{
Rabi responses measured following microwave thermal loading.
(a) Rabi oscillations for the nominal 50~ns $\pi$-pulse
series, comparing a 30~ns post-heating wait with the
no-heating reference.
(b) and (c) Fitted effective oscillation frequencies,
$\Omega_{\mathrm{eff}}/2\pi$, as functions of the
post-heating waiting time for nominal $\pi$-pulse
durations of 50 and 200~ns, respectively.
In both series, the fitted oscillation frequency approaches the
corresponding no-heating reference as the waiting time
increases.
These observations are consistent with heating-related changes in the
driven-spin response but do not independently quantify thermal detuning.
In panels (b) and (c), error bars indicate the sample
standard deviations of the fitted frequencies.
}
    \AltText{Three-panel Rabi diagnostic. Panel (a) overlays the no-heating and
    short-wait Rabi traces for the nominal 50-nanosecond series. Panels (b) and (c) show
the fitted effective oscillation frequency as a function of waiting time for the 50-
and 200-nanosecond series, respectively. Both heated responses approach their
corresponding no-heating references as the waiting time increases.}
    \label{fig:rabi_response_and_frequency}
\end{figure*}

Following frequency-detuned microwave heating, the measured Rabi
oscillations and their fitted effective frequencies differ from their no-heating references.
Figure~\ref{fig:rabi_response_and_frequency}(a) compares the nominal 50~ns $\pi$-pulse series, while
Figs.~\ref{fig:rabi_response_and_frequency}(b) and
\ref{fig:rabi_response_and_frequency}(c) show the waiting-time dependence of fitted $\Omega_{\mathrm{eff}}/2\pi$ for the
50 and 200~ns series; Table~\ref{tab:rabi_fit_results} summarizes all three nominal pulse-duration
series.
At the shortest measured waiting time, $t_{\mathrm{wait}}=30$~ns,
the fitted frequencies exceed their respective no-heating references
in all three series.

\begin{table}[!ht]
    \centering
    \caption{
Rabi-fitting results grouped by nominal $\pi$-pulse duration. The
quantity $\Omega_{\mathrm{eff}}/2\pi$ denotes the fitted effective oscillation
frequency. Uncertainties indicate the sample standard deviations of the
fitted frequencies.}
    \AltText{Table of phenomenological Rabi-fit results for nominal
    50-, 82-, and 200-nanosecond pi-pulse series. Rows indicate the heating condition,
waiting time, and fitted effective oscillation frequency, with sample standard
deviations obtained from stochastic refits.}
    \label{tab:rabi_fit_results}

    \begin{ruledtabular}
    \begin{tabular}{cccc}
        \shortstack{Nominal $\pi$-pulse\\
        length $\tau_{\pi}^{\mathrm{nom}}$ (ns)}
        &
        Heating
        &
        \shortstack{$t_{\mathrm{wait}}$\\(ns)}
        &
        \shortstack{Fitted frequency\\
        $\Omega_{\mathrm{eff}}/2\pi$ (MHz)}
        \\
        \colrule

        \multirow{4}{*}{50}
        & No  & --  & $10.018\pm0.096$ \\
        & Yes & 30  & $10.858\pm0.101$ \\
        & Yes & 90  & $10.612\pm0.101$ \\
        & Yes & 500 & $10.171\pm0.080$ \\
        \colrule

        \multirow{2}{*}{82}
        & No  & -- & $6.680\pm0.072$ \\
        & Yes & 30 & $6.804\pm0.055$ \\
        \colrule

        \multirow{4}{*}{200}
        & No  & --  & $2.076\pm0.076$ \\
        & Yes & 30  & $2.325\pm0.074$ \\
        & Yes & 90  & $2.226\pm0.067$ \\
        & Yes & 500 & $2.113\pm0.055$ \\
    \end{tabular}
    \end{ruledtabular}
\end{table}

For the 50 and 200~ns series, the fitted effective frequency approaches its no-heating reference as $t_{\mathrm{wait}}$ increases.
In the 50~ns series, it decreases from 10.858~MHz at
$t_{\mathrm{wait}}=30$~ns to 10.171~MHz at 500~ns,
approaching the no-heating value of 10.018~MHz; the 200 ns series shows a similar trend.
The recovery observed in both series is consistent with relaxation
of a transient, heat-related perturbation following microwave loading.

These measurements establish a waiting-time-dependent change in the
ensemble-averaged driven-spin response. The observed Rabi response depends on distributions of
local resonance frequencies and microwave coupling strengths; strain,
local electric and magnetic fields, and hyperfine environments may
contribute to resonance broadening, while coupling inhomogeneity can
produce nonuniform rotations \cite{Blinder2024Inhomogeneous,Poulsen2022Optimal}.
Because ensemble-averaged oscillations depend nonlinearly on detuning,
apparent frequency, contrast, and decay can also change \cite{Sewani2020Coherent,Magaletti2024ModellingRabi,Poulsen2022Optimal}.
The observations are therefore consistent with heating-related
distortions without independently quantifying thermal detuning or uniquely identifying their microscopic origin
(Sec.~S8).

\subsection{Sequence-dependent control-error predictions}
\label{sec:thermal_error_map}

\begin{figure*}[!t]
    \centering
    \includegraphics[width=\AIPFullFigureWidth]
    {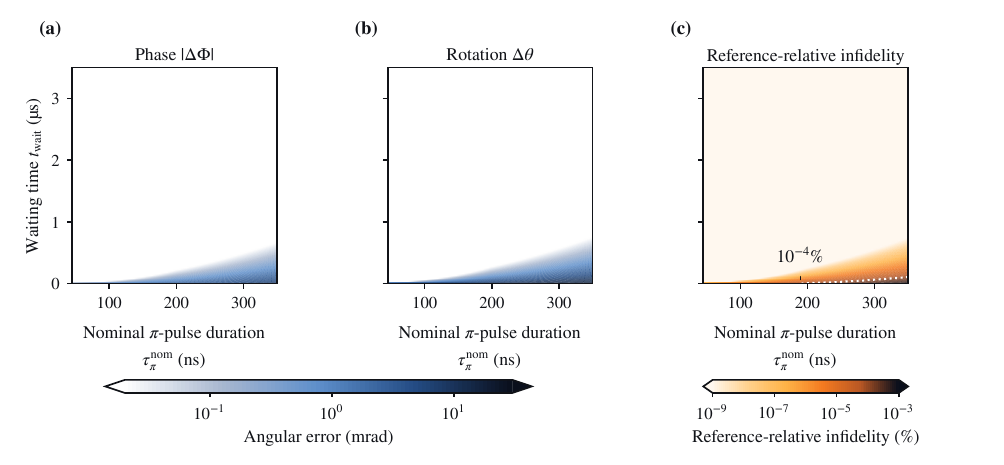}
    \caption{Ramsey-constrained, model-predicted control-error maps for the BDD circuit.
    (a) Inter-pulse phase difference $|\Delta\Phi|$ and (b) detuning-induced rotation error
$\Delta\theta$, both plotted on the same logarithmic scale in mrad. (c) Time-ordered, reference-relative average gate infidelity
calculated within the reduced-order model, expressed as a percentage.
The calculations use piecewise log--log interpolation of the four
measured incident powers at the BDD, with endpoint extrapolation
beyond 50--300~ns, and evaluate the separable
$G_{\mathrm{eff}}(P,\tau_{\mathrm{heat}})$ at each pulse duration.
The evaluated conditions extend beyond the published Ramsey
calibration domain in heating duration and, for some conditions,
microwave power.
The contour marks a predicted reference-relative average
gate infidelity of $10^{-4}\%$.}
    \AltText{Three logarithmic design maps plotted against nominal pi-pulse duration and
post-heating waiting time. Panels (a) and (b) show the inter-pulse phase difference and
detuning-induced rotation error in milliradians. Panel (c) shows the exact time-ordered
reference-relative average gate infidelity in percent, including the nominal
engineering-target contour.}
    \label{fig:thermal_error_maps}
\end{figure*}

The control-error maps use the transient NV detuning predicted by the Ramsey-constrained one-node thermal model.
This modeled detuning yields the inter-pulse phase mismatch
$|\Delta\Phi|$ and detuning-induced rotation error $\Delta\theta$
shown in Figs.~\ref{fig:thermal_error_maps}(a) and
\ref{fig:thermal_error_maps}(b), respectively.
Both quantities decrease with increasing post-heating waiting time,
consistent with relaxation of residual thermal detuning.
Across the evaluated parameter grid, $\Delta\theta$ exceeds
$|\Delta\Phi|$, indicating that rotation-axis misalignment is the
larger of these two angular diagnostics under the nominal model.

The detuning-induced rotation-axis error also exceeds the
amplitude-induced rotation-angle error under the nominal model.
At grid points with $\Delta\theta>10^{-10}$~rad,
the amplitude-induced error is at most
$1.05\times10^{-3}$ of the detuning-induced error
at the same operating point (Secs.~S7.C and S7.D).
This ratio does not determine the individual contributions
of these two errors to the exact reference-relative gate infidelity.

To quantify the gate-level consequence of the modeled thermal
detuning, we calculate the exact reference-relative average gate
infidelity using time-ordered spin propagators for the reference
and heated dynamics (Fig.~\ref{fig:thermal_error_maps}(c)).
Under the nominal BDD model, this infidelity decreases with
increasing post-heating waiting time, particularly for longer
nominal $\pi$-pulse durations.

We use two illustrative error targets to assess the required
waiting time.
The BDD model predicts that the $10^{-3}\%$ target is met
without additional waiting throughout the displayed grid.
For the $10^{-4}\%$ target, shorter pulses require no
additional waiting, whereas longer pulses require up to
approximately $0.1~\mu\mathrm{s}$.

The predicted error maps extend the published
$2$--$10~\mu\mathrm{s}$ Ramsey calibration to sub-microsecond
pulses.
The present 200~ns Ramsey measurements provide a qualitative
comparison but do not independently validate this extrapolation.
The one-node model also neglects spatial temperature gradients
across the antenna, substrate, and interface.
Recent electrostatic calculations predict equilibrium NV$^{-}$
depletion within approximately 60--80~nm of the BDD interface
for a representative nitrogen concentration of 1~ppm in the
strongly screened BDD regime.~\cite{Koga2026ChargeState}
These results suggest limited equilibrium charge-state
perturbations for NV centers sufficiently far from the
interface.
Transient charge-state dynamics under optical excitation
or microwave heating are not included in the present model.
The calculated waiting times therefore provide design
estimates that require experimental validation.

\subsection{Conditional comparison of BDD and Au control circuits}

\begin{figure*}[!t]
    \centering
    \includegraphics[width=\AIPFullFigureWidth]
    {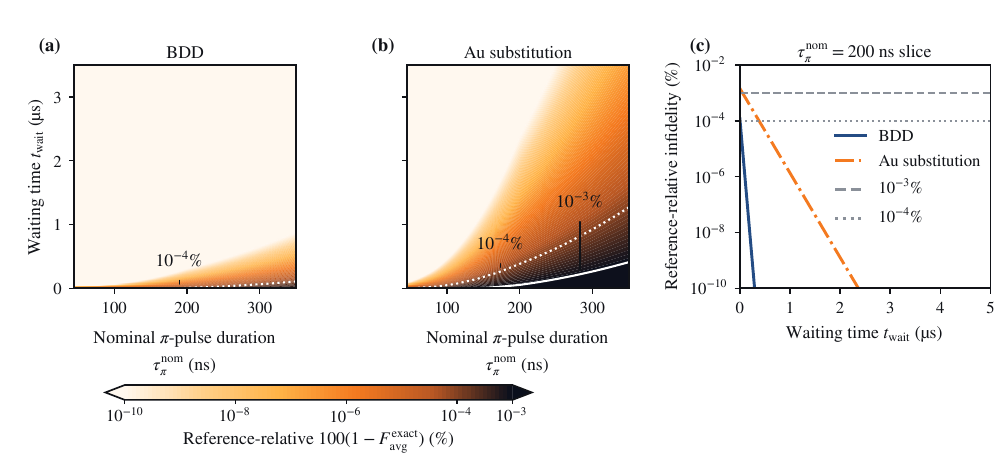}
    \caption{Controlled BDD--Au model substitution using a common logarithmic
    scale for exact reference-relative infidelity. (a) The BDD case uses the measured-power
schedule, with piecewise log--log interpolation and endpoint extrapolation, together
with the one-node $G_{\mathrm{eff}}$ surface. (b) The same-geometry Au substitution
applies the specified material-replacement rules while retaining the BDD port
acceptance, fixed $C_{\mathrm{th}}$, and current-to-Rabi conversion. (c) Representative
200 ns slices. The Au results are obtained by parameter substitution,
not by measurement.}
    \AltText{Three-panel controlled model substitution. Panels (a) and (b)
    show exact reference-relative infidelity maps for BDD and the specified Au
substitution on the same logarithmic scale. Panel (c) compares their 200-nanosecond
waiting-time slices against two illustrative engineering targets.}
    \label{fig:bdd_au_comparison}
\end{figure*}

We examine how the electrical and thermal properties of the
microwave circuit affect the predicted control errors by
substituting Au for BDD in the model.
The substitution retains the BDD geometry, port acceptance,
fixed $C_{\mathrm{th}}$, and current-to-Rabi conversion,
while recalculating microwave dissipation under the specified
same-current condition (Sec.~S10).
The Au response is a model prediction rather than an
independently calibrated device response.

Across the common grid, the nominal BDD model predicts a maximum exact
reference-relative infidelity of $6.92\times10^{-4}\%$
(Fig.~\ref{fig:bdd_au_comparison}(a)).
For longer nominal pulse durations, meeting the $10^{-4}\%$
target requires up to approximately $0.1~\mu\mathrm{s}$
of additional waiting.
For the controlled Au substitution, the corresponding maximum is
$3.01\times10^{-3}\%$, and the $10^{-4}\%$ target crossing extends to
approximately $1.3~\mu\mathrm{s}$
(Fig.~\ref{fig:bdd_au_comparison}(b)).
Figure~\ref{fig:bdd_au_comparison}(c) compares representative waiting-time
dependence for a nominal 200~ns $\pi$-pulse.
Thus, the prescribed device-level parameters lead to different sequence-level timing requirements that are not determined by steady-state temperature alone.

A quantitative experimental comparison of BDD and Au would
require independent characterization of the Au device,
including its impedance matching, accepted-power partition,
heat-capacity scale, geometry, and local thermal coupling.
Application to other on-chip microwave structures likewise
requires device-specific calibration of accepted power,
thermal response, spin-frequency shifts, and control response
(Sec.~S11).

\section{Conclusion}

We quantified microwave-heating-induced spin-control errors
in an integrated BDD circuit using a one-node thermal model
constrained by the published 25-condition Ramsey dataset
and exact time-ordered spin propagation.
Complementary Rabi measurements revealed
waiting-time-dependent changes in the driven-spin response
after microwave loading, although they did not independently
quantify thermal detuning.

For the nominal BDD model, the predicted reference-relative
average gate infidelity satisfies an illustrative target
of $10^{-3}\%$ per operation without additional waiting
across the evaluated conditions
(Fig.~\ref{fig:thermal_error_maps}(c)).
The more stringent $10^{-4}\%$ target requires up to
approximately $0.1\,\mu\mathrm{s}$ of waiting for longer
nominal $\pi$-pulse durations.
The BDD--Au parameter substitution further illustrates
how the assumed electrical and thermal properties affect
these timing requirements.

The predictions depend on the one-node approximation,
the microwave-power reference-plane assumptions, and
extrapolation of the published 2--10~$\mu$s Ramsey calibration.
Ramsey measurements with approximately 100~ns heating
pulses at multiple waiting times, combined with raw-waveform
analysis and microwave-power calibration at a defined
reference plane, would test the short-pulse predictions.
Other integrated microwave-control structures require
device-specific recalibration.
The calculated error maps connect device-level thermal
responses to the pulse durations and waiting times required
to meet specified control-error targets.

\section*{SUPPLEMENTARY MATERIAL}

See the Supplementary Material for microwave-circuit characterization
(Sec.~S1), current-to-Rabi calibration (Sec.~S2), and reduced-order
model and fidelity derivations (Sec.~S3).
Additional analyses cover normalized sensitivity metrics (Sec.~S4),
Ramsey fitting and conductance calibration (Secs.~S5 and S6),
and amplitude-induced errors, ensemble effects, strain,
material substitution, and framework extensions (Secs.~S7--S11).

\section*{ACKNOWLEDGMENTS}
This work was supported by JSPS KAKENHI Grant Numbers JP26K22715 and
JP26H02233; JST FOREST Program Grant Number JPMJFR2547;
the National Research Foundation of Korea under Award/Contract Numbers
RS-2024-00442710 and RS-2025-25454922; the Institute of Information
\& Communications Technology Planning \& Evaluation under Award/Contract
Numbers RS-2025-02219034 and RS-2025-25464252; and the Korea Institute of
Science and Technology under Award/Contract Number 26E0011. E.K. was
supported by JST SPRING, Japan, Grant Number JPMJSP2180. M.O. was supported
by the JSPS Grant-in-Aid for JSPS Fellows, Grant Number JP24KJ1035.

The authors used ChatGPT (OpenAI) to assist with language editing, manuscript organization, and clarity of scientific presentation. All scientific analyses, numerical calculations, interpretation of results, and final manuscript content were reviewed and validated by the authors, who take full responsibility for the accuracy and integrity of the work.

\section*{AUTHOR DECLARATIONS}

\subsection*{Conflict of Interest}

R.M., Y.T., and K.A. are inventors on Japanese Patent Application Publication No.
2025-100334, which relates to boron-doped diamond circuits for spin control. M.K.,
E.L., J.L., and K.A. are inventors on a pending patent application related to
boron-doped diamond circuits. The other authors declare no conflicts of interest.

\subsection*{Author Contributions}

M. Koga: Conceptualization (lead), Methodology (lead), Software (lead),
Formal analysis (lead), Data curation (lead), Validation (equal),
Visualization (lead), Writing -- original draft (lead),
Writing -- review \& editing (lead);
J. Chang: Investigation (lead), Methodology (equal),
Data curation (equal), Validation (lead),
Writing -- original draft (supporting), Writing -- review \& editing (equal);
E. Kimura: Conceptualization (supporting), Methodology (supporting),
Formal analysis (supporting), Validation (supporting),
Writing -- review \& editing (supporting);
E. Lee: Investigation (supporting), Resources (supporting),
Writing -- review \& editing (supporting);
M. Ohkuma: Conceptualization (supporting), Methodology (supporting),
Writing -- review \& editing (supporting);
R. Matsumoto: Resources (lead), Writing -- review \& editing (supporting);
Y. Takano: Resources (supporting), Supervision (supporting),
Writing -- review \& editing (supporting);
J. Lee: Conceptualization (lead), Validation (supporting),
Supervision (lead), Project administration (equal),
Funding acquisition (equal), Writing -- review \& editing (equal);
K. Arai: Conceptualization (lead), Methodology (supporting),
Supervision (lead), Project administration (lead),
Funding acquisition (equal), Writing -- review \& editing (lead).

\section*{DATA AVAILABILITY}
The data and analysis code that support the findings of this study
are openly available in Zenodo at
\url{https://doi.org/10.5281/zenodo.23005041}.

\BeginSupplementaryMaterial

\title{Supplementary Material for: Quantifying microwave-heating-induced spin-control errors in boron-doped diamond devices}

\author{Masato Koga}
\thanks{These authors contributed equally to this work.}
\affiliation{School of Engineering, Institute of Science Tokyo, 4259 Nagatsuta-cho, Midori-ku, Yokohama,
Kanagawa 226-8501, Japan}

\author{Jinhyeok Chang}
\thanks{These authors contributed equally to this work.}
\affiliation{Center for Quantum Technology,
Korea Institute of Science and Technology, 5 Hwarang-ro 14-gil, Seongbuk-gu, Seoul 02792,
Republic of Korea}

\author{Eikichi Kimura}
\affiliation{School of Engineering, Institute of Science Tokyo, 4259 Nagatsuta-cho, Midori-ku, Yokohama,
Kanagawa 226-8501, Japan}

\author{Eunsang Lee}
\affiliation{Center for Quantum Technology,
Korea Institute of Science and Technology, 5 Hwarang-ro 14-gil, Seongbuk-gu, Seoul 02792,
Republic of Korea}

\author{Masahiro Ohkuma}
\affiliation{School of Engineering, Institute of Science Tokyo, 4259 Nagatsuta-cho, Midori-ku, Yokohama,
Kanagawa 226-8501, Japan}

\author{Ryo Matsumoto}
\affiliation{Research Center for Materials Nanoarchitectonics (MANA),
National Institute for Materials Science,
1-2-1 Sengen, Tsukuba, Ibaraki 305-0047, Japan}

\author{Yoshihiko Takano}
\affiliation{Research Center for Materials Nanoarchitectonics (MANA),
National Institute for Materials Science,
1-2-1 Sengen, Tsukuba, Ibaraki 305-0047, Japan}

\author{Junghyun Lee}
\thanks{junghyuns316@gmail.com}
\affiliation{Center for Quantum Technology,
Korea Institute of Science and Technology, 5 Hwarang-ro 14-gil, Seongbuk-gu, Seoul 02792,
Republic of Korea}

\author{Keigo Arai}
\thanks{arai.k.835f@m.isct.ac.jp}
\affiliation{School of Engineering, Institute of Science Tokyo, 4259 Nagatsuta-cho, Midori-ku, Yokohama,
Kanagawa 226-8501, Japan}

\date[]{}

\maketitle

This Supplementary Material presents the electrical characterization, model derivations,
and robustness analyses supporting the reduced-order framework described in the main
text. Section~\ref{sec:si_spara} characterizes the S-parameters of the detuned heating
pulse. Section~\ref{sec:SI_current_to_rabi_calibration} describes the calibration used
to convert microwave-drive current to Rabi frequency. Section~\ref{sec:si_model} derives
the reduced-order thermal model, driven-spin response, and coherent-error and
gate-fidelity metrics. Section~\ref{sec:si_snr_design} summarizes the
projection-noise-normalized sensitivity analysis used to compare Ramsey and Rabi
measurement conditions. Section~\ref{sec:SI_ramsey_fitting} describes the Ramsey fitting
procedure and its robustness to the choice of fitting window.
Section~\ref{sec:SI_Geff_calibration} presents the constraint on effective conductance
obtained from the published 25-point dataset, the model-selection procedure, and a
separate comparison with the present 200 ns data outside the calibration range.
Section~\ref{sec:SI_amplitude_induced_error} evaluates the secondary amplitude-induced
rotation-angle error. Section~\ref{sec:si_ensemble_inhomogeneity} discusses the
ensemble-averaged interpretation of the Ramsey and Rabi measurements.
Section~\ref{sec:si_strain} provides an order-of-magnitude estimate of strain induced by
circuit thermal expansion and explains the conditions under which strain is omitted from
the numerical maps. Section~\ref{sec:si_bdd_au_comparison} details the controlled
BDD--Au model-substitution calculation, and Sec.~\ref{sec:si_generality} discusses the
framework's generality and potential extensions.

\section{S-parameter characterization of the detuned heating pulse}
\label{sec:si_spara}

In the main experiment, resonant spin-control pulses were applied at 3.00~GHz, whereas
the heating pulse was applied at 3.05~GHz, a 50~MHz offset intended to reduce direct
resonant excitation of the target spin transition. Here, we assess whether this
frequency offset substantially changes the electrical loading at the microwave delivery
system's input port. This port-level characterization does not resolve the spatial
distribution of microwave dissipation or the local Joule-heating power generated near
the measured NV center.

To deliver the two pulse types, the microwave
system was driven by a two-channel arbitrary
waveform generator (Tektronix AWG70002A).
The resonant-control and detuned-heating paths
were amplified using ZX60-43-S+ and ZX60-V82-S+
amplifiers, respectively. A 4-dB attenuator (BW-V4-1W54+) was
inserted after the ZX60-43-S+ amplifier in the resonant-control path to compensate for
the difference in amplifier gains and approximately equalize the gains of the two paths
before they were combined. The paths were then combined using a ZAC622-100W+
diplexer/combiner, followed by a ZHL-16W-43-S+ high-power amplifier before the signal
reached the BDD antenna.

\begin{figure}[!t]
    \centering

    \includegraphics[
        width=\AIPHalfFigureWidth
    ]{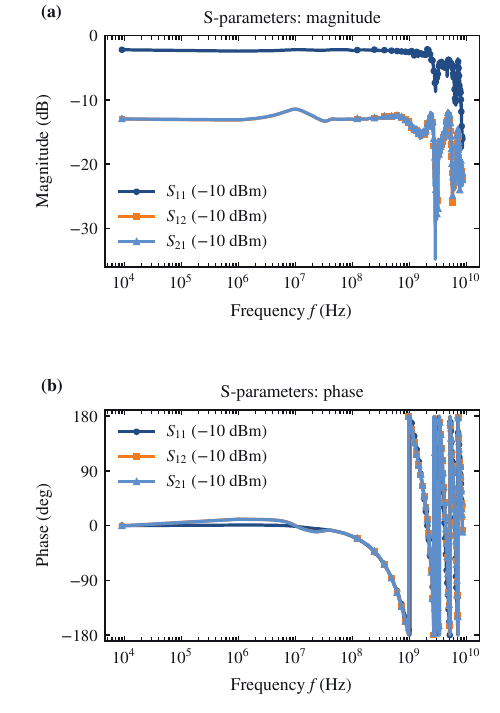}

    \caption{
(a) Magnitude and (b) phase of the measured $S_{11}$, $S_{12}$, and $S_{21}$ over the
investigated broadband frequency range. The antenna-input accepted-power fractions at
3.00 and 3.05~GHz are calculated from $S_{11}$ and reported below. }
    \AltText{
    Two stacked panels show (a) the magnitude and (b) the phase of the measured S-parameters
over a broad frequency range. The reflection and transmission responses vary with
frequency, with pronounced changes in the gigahertz range. }

    \label{fig:si_sparams}
\end{figure}

Immediately before the BDD antenna,
the incident microwave power is denoted
by $P_{\mathrm{in}}$.
The power accepted at the antenna input is
\begin{equation}
    P_{\mathrm{acc}}(f)
    =
    P_{\mathrm{in}}(f)
    \left[
        1-\left|S_{11}(f)\right|^2
    \right],
    \label{eq:si_pacc}
\end{equation}
where $P_{\mathrm{acc}}$ is the antenna-input accepted power, and the corresponding
accepted-power fraction is $\eta_{\mathrm{acc}}(f)=1-\left|S_{11}(f)\right|^2$.
Figure~\ref{fig:si_sparams} shows the measured S-parameters of the microwave delivery
line over the investigated frequency range.

The measured reflection levels were
$20\log_{10}|S_{11}|\approx-5.98~\mathrm{dB}$
at 3.00~GHz and
$20\log_{10}|S_{11}|\approx-6.50~\mathrm{dB}$
at 3.05~GHz, corresponding to linear
voltage-wave magnitudes of
$|S_{11}|\approx0.502$ and $0.473$, respectively.
The accepted-power fractions are therefore
\begin{equation}
    \eta_{\mathrm{acc}}(3.00~\mathrm{GHz})\approx 0.748,
    \qquad
    \eta_{\mathrm{acc}}(3.05~\mathrm{GHz})\approx 0.776,
    \label{eq:si_eta_values}
\end{equation}
a difference of approximately $0.028$ in absolute terms, or about $3.8\%$ relative to
the 3.00~GHz value. Thus, the 50~MHz frequency offset has only a modest effect on the
antenna-input accepted-power fraction, supporting the treatment of the 3.05~GHz pulse as
an approximately equivalent circuit-level thermal load relative to the 3.00~GHz control
pulse.

Three qualifications apply to this interpretation. First, the accepted power defined in
Eq.~\eqref{eq:si_pacc} is not necessarily equal to the local Joule power dissipated in
the BDD region nearest the measured NV center. Accepted power may be partitioned among
conductor loss, substrate loss, radiation, transmission through the delivery structure,
and dissipation in surrounding components. Second, the modest change in the antenna-input
accepted-power fraction does not imply an
unchanged two-port response. The measured
transmission coefficient $S_{21}$ exhibited
a stronger frequency dependence over the same
interval. Thus, the effective model uses the
accepted-power fraction as its thermal-loading
coordinate without assuming that the complete
two-port response is unchanged between
3.00 and 3.05~GHz. Third, the accepted-power fraction was
calculated from an $S_{11}$ trace measured
using a vector network analyzer (VNA)
at $-10$~dBm. This measurement therefore
establishes a small-signal reference coordinate
rather than a power-resolved scattering
relationship. Possible power-dependent changes in matching or loss are
absorbed into the fitted effective thermal response; the analysis does not assume that
the complete high-power two-port response remains invariant.

\section{Current-to-Rabi conversion calibration}
\label{sec:SI_current_to_rabi_calibration}

This section describes the calibration used to relate microwave input power to the
nominal $\pi$-pulse duration. This calibration uses the representative input-power
conditions listed in Table~\ref{tab:si_power_budget} to assess whether a single
effective current-to-Rabi conversion factor can describe them.

The timing conventions follow those used in the main text. The detuned-heating duration
is $\tau_{\mathrm{heat}}$, the nominal resonant $\pi$-pulse duration associated with a
power setting is $\tau_{\pi}^{\mathrm{nom}}$, the control-gate duration is
$\tau_{\mathrm{ctrl}}$, and the independently varied Rabi-probe duration is $\tau$. In
the comparative maps, $\tau_{\mathrm{heat}}=\tau_{\mathrm{ctrl}}
=\tau_{\pi}^{\mathrm{nom}}$.

\subsection{Power reference plane}

For the present measurements, $P_{\mathrm{in}}$
denotes the incident microwave power measured
immediately before the BDD antenna. 
The measured $P_{\mathrm{in}}$ values for nominal
pulse durations of 50, 82, 200, and 300~ns
are 33.8, 29.4, 19.6, and 17.0~dBm,
respectively.
These incident-power values are distinct from
the one-port accepted-power coordinate
$P_{\mathrm{acc}}$ defined in
Sec.~\ref{sec:si_spara}.
The latter does not represent a direct
calorimetric measurement of local heating
in the BDD region.
\begin{table*}[!tbp]
\centering
\caption{Microwave conditions measured immediately before the BDD antenna.}
\AltText{Four-row table listing the nominal pulse duration, AWG output
voltage, and directly measured incident power immediately before the
BDD antenna in watts and dBm. Incident power decreases as the nominal
pulse duration increases.}
\label{tab:si_power_budget}
\begin{ruledtabular}
\begin{tabular}{cccc}
$\tau_{\pi}^{\mathrm{nom}}$ (ns) & AWG output (mVpp) &
$P_{\mathrm{in}}$ (W) & $P_{\mathrm{in}}$ (dBm) \\
\colrule
50  & 325   & 2.41 & 33.8 \\
82  & 135   & 0.874 & 29.4 \\
200 & 45    & 0.0917 & 19.6 \\
300 & 33.8 & 0.0496 & 17.0 \\
\end{tabular}
\end{ruledtabular}
\end{table*}

The four measured power values in
Table~\ref{tab:si_power_budget}
are used for the present short-pulse Ramsey
comparisons and current-to-Rabi calibration.
These values also serve as the measured
reference points for the power schedule
used in the control-error maps.
The published 25-condition Ramsey calibration
instead uses the separate power values listed in
Table~\ref{tab:si_ohkuma_grid}.

\subsection{Effective current definition}

The effective current used in the current-to-Rabi
calibration is constructed from the antenna-input
accepted power and the real part of the antenna
impedance. For the 3.00~GHz resonant-control pulse,
the accepted power is calculated using the measured
one-port reflection coefficient:
\begin{equation}
    P_{\mathrm{acc}}
    =
    P_{\mathrm{in}}
    \eta_{\mathrm{acc}}^{\mathrm{ctrl}},
    \qquad
    \eta_{\mathrm{acc}}^{\mathrm{ctrl}}
    =
    1-\left|S_{11}^{\mathrm{ctrl}}\right|^2.
    \label{eq:SI_Pabs_current_to_rabi}
\end{equation}
For the measured resonant-control reflection level
$20\log_{10}|S_{11}^{\mathrm{ctrl}}|
\approx-5.98~\mathrm{dB}$,
\begin{equation}
    \left|S_{11}^{\mathrm{ctrl}}\right|
    =
    0.502,
    \qquad
    \eta_{\mathrm{acc}}^{\mathrm{ctrl}}
    =
    0.748.
\end{equation}
This accepted-power fraction is held fixed in the reduced-order model;
temperature-dependent changes in the reflection coefficient are not included.

The real part of the antenna impedance is
obtained from an electrical model that represents
the antenna as a temperature-dependent resistance
in parallel with a fixed electrical shunt capacitance.
For material $m\in\{\mathrm{BDD},\mathrm{Au}\}$,
\begin{equation}
\begin{aligned}
Z_{\mathrm{ant},m}(T,\omega)
&=
\left[
\frac{1}{R_m(T)}+i\omega C_{\mathrm{elec}}
\right]^{-1} \\
&=
\frac{R_m(T)}
{1+i\omega R_m(T)C_{\mathrm{elec}}}.
\end{aligned}
\end{equation}
Therefore,
\begin{equation}
\operatorname{Re}Z_{\mathrm{ant},m}(T,\omega)
=
\frac{R_m(T)}
{1+[\omega R_m(T)C_{\mathrm{elec}}]^2},
\end{equation}
where
\begin{equation}
R_m(T)
=
R_{m,\mathrm{ref}}
\frac{\rho_m(T)}{\rho_{m,\mathrm{ref}}}.
\end{equation}
The thermal model uses a baseline temperature of $T_0=293.5~\mathrm{K}$
(20.3~$^{\circ}$C). For both BDD and Au, the electrical resistivity and resistance are
referenced to 300~K.

The model uses $C_{\mathrm{elec}}=1.89~\mathrm{pF}$, obtained from the parallel-RC fit
to impedance data previously reported for the same BDD1 device by Ohkuma et
al.~\cite{Ohkuma2026}, who obtained $C=1.890\pm0.004~\mathrm{pF}$. In the present
calculation, $C_{\mathrm{elec}}$ is held fixed and is not refitted to the measured
$S$-parameter trace or the Ramsey/Rabi data. It should therefore be regarded as a fixed
electrical-model input inherited from the BDD1 characterization,
rather than as an independent capacitance measurement of the
present device.

For BDD, we adopt an empirical linear approximation to the temperature-dependent
resistivity reported previously for the same BDD1 device by Ohkuma et
al.~\cite{Ohkuma2026}:
\begin{equation}
\rho_{\mathrm{BDD}}(T)
=
\left[
2.0\times10^{-7}
\left(\frac{T}{\mathrm{K}}\right)
+9.0\times10^{-4}
\right]
\Omega\,\mathrm{cm}.
\end{equation}

Evaluating the adopted BDD relation at the electrical reference
temperature $T_{\mathrm{ref}}=300~\mathrm{K}$ gives
\begin{equation}
\rho_{\mathrm{BDD},300}
=
9.60\times10^{-4}~\Omega\,\mathrm{cm}
=
9.60\times10^{-6}~\Omega\,\mathrm{m}.
\end{equation}
This value is consistent with the room-temperature BDD1 resistivity of
$9.8\times10^{-4}~\Omega\,\mathrm{cm}$ previously reported for the same device by Ohkuma
et al.~\cite{Ohkuma2026}. The temperature-dependent relation is therefore treated as
a previously measured material-property input for the same BDD1 device, not as a new
resistivity measurement performed in this study. Its coefficients were not fitted to the
transient Ramsey or Rabi data analyzed here.

For Au, the resistivity is modeled as
\begin{equation*}
\begin{aligned}
\rho_{\mathrm{Au}}(T)
&=
\rho_{\mathrm{Au},300}
\left[
1+\beta_{\mathrm{Au}}(T-300~\mathrm{K})
\right], \\
\rho_{\mathrm{Au},300}
&=
2.30\times10^{-8}~\Omega\,\mathrm{m}, \\
\beta_{\mathrm{Au}}
&=
3.4\times10^{-3}~\mathrm{K}^{-1}.
\end{aligned}
\end{equation*}

The Au relation is a linear approximation for bulk gold near room temperature, based on
the recommended resistivity data reported by Matula.\cite{Matula1979} Its parameters are
fixed inputs for the controlled substitution, not measurements of a fabricated Au
antenna.

Combining the accepted power with the real
part of the temperature-dependent antenna
impedance gives the effective RMS-current coordinate:
\begin{equation}
    I_{\mathrm{rms}}(T)
    =
    \left[
    \frac{P_{\mathrm{acc}}}
    {\operatorname{Re}Z_{\mathrm{ant}}(T)}
    \right]^{1/2}.
    \label{eq:SI_Irms_current_to_rabi}
\end{equation}
The resulting $I_{\mathrm{rms}}$ is a circuit-estimated effective current, not a direct
measurement of the local antenna current or the microwave magnetic field at the NV
position. The conversion factor derived below is therefore expressed in units of
$\mathrm{Hz/A_{rms}}$.

\subsection{Current-to-Rabi conversion factor}

For a pulse with a time-dependent antenna temperature $T(t)$, the effective current is
defined as $I(t)\equiv I_{\mathrm{rms}}[T(t)]$.
To evaluate this current during the calibration, the temperature evolution was
calculated using a conservative slow-relaxation timescale of $50~\mu\mathrm{s}$.
This timescale is not a measured thermal relaxation time and is used only for
the current-to-Rabi calibration.
The resulting effective current is assumed to be proportional to the Rabi frequency:
\begin{equation}
    f_{\mathrm{Rabi}}(t)
    =
    k_t \left| I(t) \right|,
    \qquad
    \Omega_{\mathrm{R}}(t)
    =
    2\pi k_t \left| I(t) \right|,
    \label{eq:SI_fRabi_kt}
\end{equation}
where $k_t$ is the effective current-to-Rabi conversion factor. For each calibration
point $i$, the pulse area is calculated by integrating the temperature-dependent Rabi
angular frequency over the corresponding nominal $\pi$-pulse duration:
\begin{equation}
    \theta_i
    =
    \int_0^{\tau_{\pi,i}^{\mathrm{nom}}}
    \Omega_{\mathrm{R},i}(t)\,dt
    =
    2\pi k_t
    \int_0^{\tau_{\pi,i}^{\mathrm{nom}}}
    \left|I_i(t)\right| dt
    \equiv
    2\pi k_t A_i ,
\end{equation}
where $A_i$ is the corresponding current integral. Applying the $\pi$-pulse condition,
$2\pi k_t A_i=\pi$, gives the pointwise conversion factor
\begin{equation}
    k_{t,i}
    =
    \frac{1}{2A_i}.
    \label{eq:SI_kt_pointwise}
\end{equation}

\subsection{Single-\texorpdfstring{$k_t$}{kt} calibration}

\begin{figure*}[!tbp]
    \centering
    \includegraphics[width=\AIPFullFigureWidth]{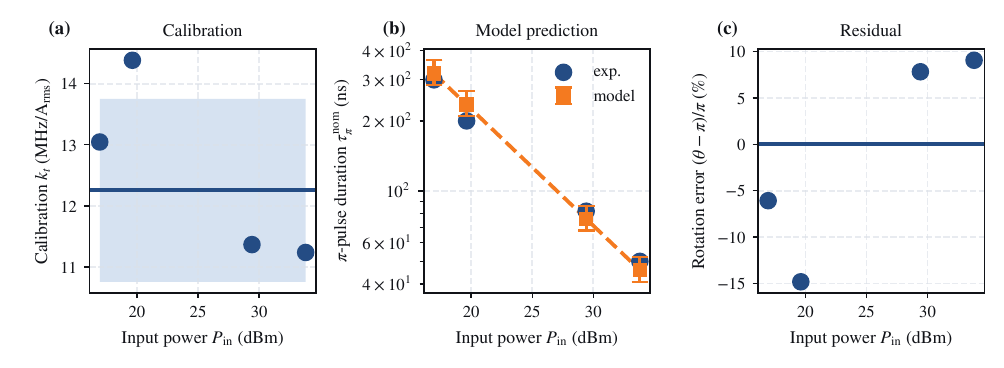}
    \caption{
    Current-to-Rabi conversion calibration relating microwave input power to nominal
$\pi$-pulse duration. The calibration uses the pulse-area condition $2\pi
k_t\int_0^{\tau_{\pi}^{\mathrm{nom}}}|I(t)|dt=\pi$, with the effective RMS current
calculated from the accepted microwave power and the real part of the antenna impedance.
The four pointwise calibration values are summarized by the global least-squares
conversion factor $k_t^\ast = 12.3~\mathrm{MHz/A_{rms}}$, with an inter-point scatter of
$s_{k_t}=1.50~\mathrm{MHz/A_{rms}}$, corresponding to the sample standard deviation of
the four pointwise values rather than a propagated experimental uncertainty. The model
approximately reproduces the representative $\pi$-pulse conditions of $50$, $82$, $200$,
and $300~\mathrm{ns}$; the residual scatter quantifies the limitations of using a single
conversion factor. }
    \AltText{Three-panel calibration plot linking incident power,
    effective RMS current, and nominal pi-pulse duration. The four measured calibration
points are summarized by a single conversion factor. The reported scatter of 1.50
megahertz per ampere represents inter-point variability, not propagated experimental
uncertainty.}
    \label{fig:SI_current_to_rabi_calibration}
\end{figure*}

The pointwise conversion factors $k_{t,i}$ derived above are represented by a
single effective factor $k_t^\ast$.
This factor is determined from the four representative calibration conditions
by minimizing the equal-weight least-squares pulse-area residual:
\begin{equation}
    \sum_i
    \left(
        k_t A_i-\frac{1}{2}
    \right)^2,
\end{equation}
yielding
\begin{equation}
    k_t^\ast
    =
    \frac{\sum_i A_i/2}
         {\sum_i A_i^2}.
    \label{eq:SI_kt_LS_solution}
\end{equation}
Using the representative $50$, $82$, $200$, and $300~\mathrm{ns}$
conditions, the least-squares solution gives
\begin{equation}
    k_t^\ast
    =
    12.3~\mathrm{MHz/A_{rms}}.
    \label{eq:SI_kt_value}
\end{equation}
The sample standard deviation of the four pointwise conversion factors is
$s_{k_t}=1.50~\mathrm{MHz/A_{rms}}$.
This inter-point spread characterizes the limitations of the single-conversion-factor
approximation and should not be interpreted as a propagated experimental uncertainty.

\subsection{Prediction of the nominal \texorpdfstring{$\pi$}{pi}-pulse lengths}

Using the calibrated conversion factor $k_t^\ast$,
the nominal $\pi$-pulse duration for a given
microwave input power is predicted by solving
\begin{equation}
    \int_0^{\tau_{\pi}^{\mathrm{nom}}}
    2\pi k_t^\ast
    \left| I(t) \right|
    dt
    =
    \pi,
    \label{eq:SI_taupi_prediction}
\end{equation}
while accounting for the temperature dependence of
the antenna impedance and current during the pulse.
The resulting $\tau_{\pi}^{\mathrm{nom}}(P_{\mathrm{in}})$
relation is shown in
Fig.~\ref{fig:SI_current_to_rabi_calibration}(b).
This relation captures the expected trend:
increasing $P_{\mathrm{in}}$ shortens the nominal
$\pi$-pulse duration.
At the four calibration conditions corresponding
to nominal durations of 50, 82, 200, and 300~ns,
the residual deviations shown in
Fig.~\ref{fig:SI_current_to_rabi_calibration}(c)
quantify the limitations of using a single
effective conversion factor.

\section{Reduced-order model and coherent-error metrics}
\label{sec:si_model}

\subsection{Accepted power and one-node reduced-order thermal model}
\label{sec:si_thermal_model}

The one-node reduced-order thermal model uses the
antenna-input accepted power
$P_{\mathrm{acc}}=P_{\mathrm{in}}(1-|S_{11}|^2)$
defined in Sec.~\ref{sec:si_spara}.
For the 3.05~GHz heating pulse, the measured
accepted-power fraction is
\[
\eta \equiv \eta_{\mathrm{acc}}(3.05~\mathrm{GHz})
=1-\left|S_{11}(3.05~\mathrm{GHz})\right|^2
=0.776.
\]
Defining $\Delta T=T-T_0$, the one-node reduced-order
thermal model is
\begin{equation}
C_{\mathrm{th}}\frac{d\Delta T(t)}{dt}
=P_{\mathrm{acc}}(t)-G_{\mathrm{eff}}\Delta T(t).
\label{eq:thermal_response}
\end{equation}
Here, $T_0=293.5~\mathrm{K}$, and $C_{\mathrm{th}}=1.93\times10^{-8}~\mathrm{J/K}$ is
held fixed. The parameter $G_{\mathrm{eff}}$ represents the effective conductance of the
reduced-order model; it is not identified with the actual thermal conductance of the
distributed BDD--diamond device. The relaxation timescale,
$\tau_{\mathrm{th}}=C_{\mathrm{th}}/G_{\mathrm{eff}}$, is derived from these parameters
rather than fitted independently. This condition-dependent timescale differs from the
fixed value of $50~\mu\mathrm{s}$ used for the current-to-Rabi calibration in Sec.~S2.

The modeled temperature rise produces a
time-dependent NV resonance shift,
\begin{equation}
\Delta f_{\mathrm{NV}}(t)=\kappa_T\Delta T(t),
\label{eq:si_deltaf_kT}
\end{equation}
where $\kappa_T$ is the NV temperature coefficient.
Together with the accepted-power relation and
the one-node thermal model, this relation establishes
the causal sequence
$P_{\mathrm{in}}\rightarrow P_{\mathrm{acc}}
\rightarrow\Delta T\rightarrow\Delta f_{\mathrm{NV}}$.
In the one-node approximation, unresolved spatial
heat transport, power partitioning, and
Ramsey-observation weighting are incorporated into
the effective parameter
$G_{\mathrm{eff}}(P,\tau_{\mathrm{heat}})$.

This effective parameter is constrained using
the published 25-condition Ramsey dataset.
For a constant-power heating pulse, the calibration
uses the nonnegative model mean
$\mu_{\mathrm{Ram}}(P,\tau_{\mathrm{heat}})$
defined in Eq.~\eqref{eq:si_ohkuma_endpoint}.
Section~\ref{sec:SI_Geff_calibration} distinguishes
this model mean from the signed observed
$\Delta f_{\mathrm{Ram}}$ values.

\subsubsection{Geometric consistency estimate for the fixed heat-capacity scale}

To assess the geometric consistency of the fixed
heat-capacity scale $C_{\mathrm{th}}$, we estimate
the heat capacity of the patterned BDD annulus.
The reported inner and outer diameters are
$D_{\mathrm{in}}=140~\mu\mathrm{m}$ and
$D_{\mathrm{out}}=200~\mu\mathrm{m}$,
respectively, with a BDD thickness of
$h=780~\mathrm{nm}$.\cite{Ohkuma2026}
Approximating the annular BDD volume as
\begin{equation}
V_{\mathrm{BDD}}=\frac{\pi}{4}
\left(D_{\mathrm{out}}^2-D_{\mathrm{in}}^2\right)h
=1.25\times10^{-14}~\mathrm{m^3},
\label{eq:si_bdd_volume}
\end{equation}
and using $\rho_{\mathrm{dia}}=3515~\mathrm{kg/m^3}$ and the measured room-temperature
diamond specific heat capacity, $c_p=509~\mathrm{J\,kg^{-1}\,K^{-1}}$,\cite{Victor1962}
gives
\begin{equation}
C_{\mathrm{BDD}}=\rho_{\mathrm{dia}}c_pV_{\mathrm{BDD}}
=2.24\times10^{-8}~\mathrm{J/K}.
\label{eq:si_bdd_heat_capacity}
\end{equation}
The fixed value of $C_{\mathrm{th}}$ is 0.862 times this annular-BDD estimate and is
therefore consistent with the nominal geometric scale. The adopted \(C_{\mathrm{th}}\)
remains a fixed nominal model parameter; Eq.~\eqref{eq:si_bdd_heat_capacity} serves only as an
independent geometric consistency check and is not used
to derive \(C_{\mathrm{th}}\). This
comparison is an order-of-magnitude estimate that neglects the leads, boron-dependent
material-property variations, the diamond substrate, interfaces, and the spatial
weighting of the temperature sensed by the Ramsey measurement. Accordingly,
$C_{\mathrm{th}}$ is treated as a
\emph{geometry-consistent nominal BDD heat-capacity scale}, not as an independently
measured calorimetric heat capacity of the complete BDD--diamond system.
The model parameters and their status are summarized in
Table~\ref{tab:si_model_parameters}.

\begin{table*}[!tbp]
\centering
\caption{Parameters used in the conditional one-node reduced-order model.}
\AltText{Model-parameter table listing the geometry-consistent fixed BDD
heat-capacity scale, temperature coefficient, measured microwave powers and
accepted-power fractions, and three fitted effective-conductance surface parameters.
Status entries distinguish measured, fixed, derived, and conditional quantities.}
\label{tab:si_model_parameters}
\resizebox{\textwidth}{!}{%
\begin{tabular}{llll}
\hline
Quantity & Value or formula & Unit & Status \\
\hline
$C_{\mathrm{th}}$ & $1.93\times10^{-8}$ & J/K & fixed nominal model scale; geometry-consistent with BDD annulus; no calorimetry \\
$T_0$ & $293.5$ & K & measured room temperature (20.3~$^{\circ}$C) \\
$\kappa_T$ & $-0.0742$ & MHz/K & NV temperature coefficient \\
$1-|S_{11}|^2$ & 0.748 (3.00 GHz), 0.776 (3.05 GHz) & 1 & measured small-signal one-port acceptance \\
$P_{\mathrm{in}}$ at 50, 82, 200, 300 ns & 2.41, 0.874, 0.0917, 0.0496 & W & measured immediately before BDD antenna \\
$G_0$ & 0.109 & W/K & selected 25-point conditional fit \\
$b_P$, $b_t$ & 0.5807, $-0.8277$ & 1 & selected separable fit; three fit parameters total \\
$k_t$ & 12.3 & MHz/A$_{\mathrm{rms}}$ & four-point fit; inter-point SD: 1.50 MHz/A$_{\mathrm{rms}}$ \\
\hline
\end{tabular}%
}
\end{table*}

\subsection{Driven-spin response under thermal detuning}
\label{sec:si_rabi_model}

The modeled NV resonance shift introduced above
enters the driven-spin response as a detuning.
To describe this response, we represent the target
electronic spin transition as an effective two-level
system $\{|g\rangle, |e\rangle\}$.
Within the rotating-wave approximation and in the
rotating frame, the effective Hamiltonian for the
constant-detuning Rabi model is
\begin{equation}
\hat{H}_{\mathrm{eff}}
=
\frac{\hbar}{2}
\begin{pmatrix}
\Delta_{\mathrm{Rabi}} & \Omega_{\mathrm{R}} \\
\Omega_{\mathrm{R}} & -\Delta_{\mathrm{Rabi}}
\end{pmatrix}
=
\frac{\hbar}{2}
\left(
\Omega_{\mathrm{R}}\sigma_x
+
\Delta_{\mathrm{Rabi}}\sigma_z
\right),
\label{eq:si_Heff}
\end{equation}
where $\Omega_{\mathrm{R}}$ is the resonant Rabi angular frequency. The angular detuning
at the start of the probe is
\begin{equation}
\Delta_{\mathrm{Rabi}}
=
2\pi \Delta f_{\mathrm{NV}}
(\tau_{\mathrm{heat}},t_{\mathrm{wait}}).
\label{eq:si_delta_rabi}
\end{equation}
Here, $\tau_{\mathrm{heat}}$ denotes the heating-pulse
duration, and $t_{\mathrm{wait}}$ denotes the waiting
time before the probe.
In this phenomenological model, the detuning
$\Delta_{\mathrm{Rabi}}$ is evaluated at the start
of the probe and assumed to remain constant during
the probe.

Following the heating pulse and waiting time, a
microwave pulse near the NV resonance frequency
is applied, and the Rabi response is measured by
sweeping its duration $\tau$.
Under the constant-detuning approximation, the
effective Rabi frequency is
$\Omega_{\mathrm{eff}} =
\sqrt{\Omega_{\mathrm{R}}^2 + \Delta_{\mathrm{Rabi}}^2}$.
Neglecting decoherence, the excited-state
probability is
\begin{equation}
P_e(\tau)
=
\frac{\Omega_{\mathrm{R}}^2}{\Omega_{\mathrm{R}}^2 + \Delta_{\mathrm{Rabi}}^2}
\sin^2\left(\frac{\Omega_{\mathrm{eff}} \tau}{2}\right).
\label{eq:si_rabi_ideal}
\end{equation}
In experiments, the Rabi-oscillation envelope decays because of the finite coherence
time. We approximate this decay as exponential, with characteristic time
$T_{\mathrm{Rabi}}$~\cite{Magaletti2024ModellingRabi}, giving
\begin{equation}
P_e(\tau)
=
\frac{1}{2}
\frac{\Omega_{\mathrm{R}}^2}
{\Omega_{\mathrm{R}}^2+\Delta_{\mathrm{Rabi}}^2}
\left[
1-
\exp\left(
-\frac{\tau}{T_{\mathrm{Rabi}}}
\right)
\cos\left(
\Omega_{\mathrm{eff}}\tau
\right)
\right].
\label{eq:si_rabi_population}
\end{equation}
This phenomenological expression is used only to interpret heat-related distortions in
the measured Rabi response presented in the Supplementary Material.

\subsection{Off-resonant excitation bound for the 3.05 GHz pulse}

A 50~MHz heater detuning reduces direct spin excitation but does not establish that such
excitation is absent. For an ideal rectangular pulse with cyclic on-resonance Rabi
frequency $f_{\mathrm{R}}$ and cyclic detuning $\delta f=50$~MHz, the upper bound on the
excited-state population and the population at pulse duration $t_p$ are
\begin{equation}
 \begin{aligned}
 P_{e,\max}&=\frac{f_{\mathrm{R}}^2}{f_{\mathrm{R}}^2+\delta f^2},\\
 P_e(t_p)&=P_{e,\max}
 \sin^2\!\left[\pi t_p\sqrt{f_{\mathrm{R}}^2+\delta f^2}\right].
 \end{aligned}
 \label{eq:si_off_resonant_bound}
\end{equation}
Using the fitted central value from the no-heating
50~ns series, $f_{\mathrm{R}}=10.018$~MHz,
gives $P_{e,\max}=3.86\%$ and
$P_e(50~\mathrm{ns})=3.77\%$.
These nonzero excitation estimates indicate
that the 50~MHz frequency offset does not
completely eliminate direct off-resonant
excitation in the idealized model.
The 50~ns heater condition, for which the
incident power measured immediately before
the BDD antenna is 33.8~dBm, is therefore
not interpreted as a purely thermal perturbation.
In addition to direct off-resonant excitation,
switching transients, spectral broadening or
harmonics, and amplitude compression may
contribute to the observed Rabi distortion
in this series.
This idealized bound therefore limits a
thermal-only interpretation of the 50~ns
Rabi response.

\subsection{Conditional detuning-only interpretation of the Rabi fits}

For this supplementary diagnostic, let $\Omega_{\mathrm{R},0}$ denote the fitted
no-heating angular frequency for each nominal pulse series.
Assuming that the increase in fitted Rabi frequency arises entirely from
detuning at a fixed transverse drive strength $\Omega_{\mathrm{R},0}$,
we infer the detuning magnitude using
\begin{equation}
 |\Delta_{\mathrm{inferred}}|
 =\sqrt{\max\!\left(0,\Omega_{\mathrm{eff}}^2
 -\Omega_{\mathrm{R},0}^2\right)}.
 \label{eq:si_delta_inferred}
\end{equation}
The ideal reference is a resonant $\pi$ rotation with fixed duration
$\tau_{\pi,0}=\pi/\Omega_{\mathrm{R},0}$:
\begin{equation}
 \begin{aligned}
 U_{\mathrm{ideal}}&=\exp(-i\pi\sigma_x/2),\\
 U_{\mathrm{act}}&=\exp\!\left[-\frac{i\tau_{\pi,0}}{2}
 (\Omega_{\mathrm{R},0}\sigma_x+
 \Delta_{\mathrm{inferred}}\sigma_z)\right],
 \end{aligned}
 \label{eq:si_conditional_unitaries}
\end{equation}
The corresponding conditional average fidelity is
\begin{equation}
 F_{\mathrm{avg}}^{(\Delta\mathrm{-only})}
 =\frac{|\operatorname{Tr}(U_{\mathrm{ideal}}^{\dagger}
 U_{\mathrm{act}})|^2+2}{6}.
\label{eq:si_conditional_favg}
\end{equation}

\begin{table}[!tbp]
\centering
\caption{Conditional detuning-only scenario values. These values assume
that the entire fitted-frequency increase arises from detuning at a fixed transverse
drive. They are not measured thermal fidelities and are not used to determine the
conditional thermal surface or its associated maps.}
\AltText{Conditional Rabi scenario table comparing fitted oscillation
frequencies and detuning-only average fidelities with and without
heating. Heated short-wait conditions show lower scenario fidelity, but
the values are diagnostic and are not used to calibrate the thermal model.}
\label{tab:si_conditional_rabi_fidelity}
\resizebox{\columnwidth}{!}{%
\begin{tabular}{ccccc}
\hline
$\tau_{\pi}^{\mathrm{nom}}$ (ns) & Heating & $t_{\mathrm{wait}}$ (ns) &
$\Omega_{\mathrm{eff}}/2\pi$ (MHz) &
$F_{\mathrm{avg}}^{(\Delta\mathrm{-only})}$ \\
\hline
50 & No  & --  & $10.018\pm0.096$ & $1.000\pm0.000$ \\
50 & Yes & 30  & $10.858\pm0.101$ & $0.890\pm0.018$ \\
50 & Yes & 90  & $10.612\pm0.101$ & $0.921\pm0.019$ \\
50 & Yes & 500 & $10.171\pm0.080$ & $0.979\pm0.015$ \\
82 & No  & --  & $6.680\pm0.072$ & $1.000\pm0.000$ \\
82 & Yes & 30  & $6.804\pm0.055$ & $0.976\pm0.015$ \\
200 & No  & --  & $2.076\pm0.076$ & $1.000\pm0.000$ \\
200 & Yes & 30  & $2.325\pm0.074$ & $0.847\pm0.066$ \\
200 & Yes & 90  & $2.226\pm0.067$ & $0.907\pm0.063$ \\
200 & Yes & 500 & $2.113\pm0.055$ & $0.978\pm0.043$ \\
\hline
\end{tabular}%
}
\end{table}
Table~\ref{tab:si_conditional_rabi_fidelity} lists the conditional detuning-only
scenario values.
Uncertainty in each fitted Rabi frequency was estimated using 300 stochastic refits.
Gaussian perturbations were applied to the averaged trace points according to their
propagated pointwise uncertainties. The reported frequency uncertainty is the sample
standard deviation of the resulting fitted-frequency distribution; it does not quantify
run-to-run repeatability.
For each heated condition, the conditional-fidelity uncertainty was propagated using 400
paired draws from the resampled distributions of $\Omega_{\mathrm{eff}}$ and the
corresponding no-heating $\Omega_{\mathrm{R},0}$. Each draw was propagated through
Eqs.~\eqref{eq:si_delta_inferred}--\eqref{eq:si_conditional_favg}; draws yielding a
negative radicand were assigned the physically allowed boundary value of zero. The
reported conditional-fidelity uncertainty is the sample standard deviation of the 400
resulting values. These uncertainties reflect stochastic-refit propagation only and
exclude model inadequacy, pulse transients, and fitting-window variation.

\subsection{Coherent-error metrics and average gate fidelity}
\label{sec:si_fidelity}

The conditional fidelities derived from the Rabi fits above are supplementary
diagnostics and are not used in the control-error maps.
For these maps, the time-dependent NV detuning is instead predicted by the
Ramsey-constrained thermal model.
The Hamiltonian structure in Eq.~\eqref{eq:si_Heff} motivates two coherent-error
diagnostics of this detuning: (i) inter-pulse phase mismatch and
(ii) rotation-axis misalignment during driven evolution.
These metrics are defined in Sec.~II.C.2 of the main text.
For the $i$th control pulse, the time-dependent angular detuning is
$
\Delta_i(t)\equiv
2\pi\Delta f_{\mathrm{NV},i}(t).
$
The accumulated phase and the corresponding inter-pulse phase mismatch are
\begin{equation}
\begin{aligned}
\Phi_i
&=
\int_0^{\tau_{\mathrm{ctrl}}}\Delta_i(t)\,dt
\\
&=
2\pi\int_0^{\tau_{\mathrm{ctrl}}}
\Delta f_{\mathrm{NV},i}(t)\,dt,
\\
\Delta\Phi
&\equiv
\Phi_2-\Phi_1.
\end{aligned}
\label{eq:si_phase_error}
\end{equation}
This definition of $\Delta\Phi$ is identical to that in Sec.~II.C.2 of the main text.
In the numerical maps, $\Phi_1$ is the reference phase of a 3.00~GHz control pulse
initiated at the measured baseline temperature of 293.5~K.
The 3.05~GHz pulse is used only to generate the thermal state, after which
$\Phi_2$ is evaluated for the same 3.00~GHz control pulse following the
specified wait.
This separation prevents the frequency-dependent electrical loading of the
detuned heater from being counted directly as a control-gate phase error.

The same thermal detuning also tilts the effective rotation axis away from
the ideal drive axis. This rotation-axis tilt is given by

\begin{equation}
\theta_{\mathrm{axis}}(t)
=
\arctan\!\left(
\frac{|\Delta(t)|}{\Omega_{\mathrm{R}}}
\right),
\qquad
\Delta\theta(t)
\equiv
2\theta_{\mathrm{axis}}(t),
\label{eq:si_axis_error}
\end{equation}

where $\theta_{\mathrm{axis}}$ is the rotation-axis tilt defined in
Sec.~II.C.2 of the main text, and $\Delta\theta$ is the corresponding
reference-relative rotation-error angle for the nominal $\pi$ rotation.

In the small-detuning limit,
$\lvert 2\pi \Delta f_{\mathrm{NV}} \rvert \ll \Omega_{\mathrm{R}}$,

\begin{equation}
\theta_{\mathrm{axis}}
\simeq
\frac{2\pi \lvert \Delta f_{\mathrm{NV}} \rvert}
{\Omega_{\mathrm{R}}},
\qquad
\Delta\theta
\simeq
\frac{4\pi \lvert \Delta f_{\mathrm{NV}} \rvert}
{\Omega_{\mathrm{R}}},
\label{eq:si_tilt_small}
\end{equation}

indicating that the reference-relative rotation-error angle increases linearly with the
detuning to first order.

The phase mismatch $\Delta\Phi$ and rotation-axis error $\Delta\theta$
are diagnostic quantities; neither alone determines the reference-relative
average gate fidelity.
To evaluate this fidelity without a small-error expansion, we use
the time-dependent Hamiltonian for each reference or heated control pulse:
\begin{equation}
H_j(t)=\frac{\hbar}{2}\left[\Omega_j(t)\sigma_x+
\Delta_j(t)\sigma_z\right],\qquad j\in\{\mathrm{ref},\mathrm{hot}\},
\label{eq:si_exact_hamiltonian}
\end{equation}
and the propagator is evaluated as a midpoint, time-ordered product:
\begin{equation}
U_j=\mathcal{T}\prod_{k=0}^{N_t-1}
\exp\!\left[-\frac{i\,\Delta t}{2}
\left(\Omega_{j,k+1/2}\sigma_x+
\Delta_{j,k+1/2}\sigma_z\right)\right].
\label{eq:si_time_ordered_product}
\end{equation}
Here, $N_t$ is the number of midpoint intervals, $\Delta t=\tau_{\mathrm{ctrl}}/N_t$,
and $\Omega_{j,k+1/2}$ and $\Delta_{j,k+1/2}$ are evaluated at $t=(k+1/2)\Delta t$. The
time-ordering operator $\mathcal{T}$ places later-time factors to the left. The exact
reference-relative single-qubit average fidelity is then
\begin{equation}
F_{\mathrm{avg}}^{\mathrm{exact}}=
\frac{\left|\operatorname{Tr}\left(U_{\mathrm{ref}}^{\dagger}
U_{\mathrm{hot}}\right)\right|^2+2}{6}.
\label{eq:si_Favg_exact}
\end{equation}
This quantity compares the heated control propagator with the reference control
propagator. It is therefore not an absolute fidelity relative to an independently
specified ideal gate, and common-mode control errors may cancel in this comparison.

\begin{figure*}[!tbp]
\centering
\includegraphics[width=\AIPFullFigureWidth]
{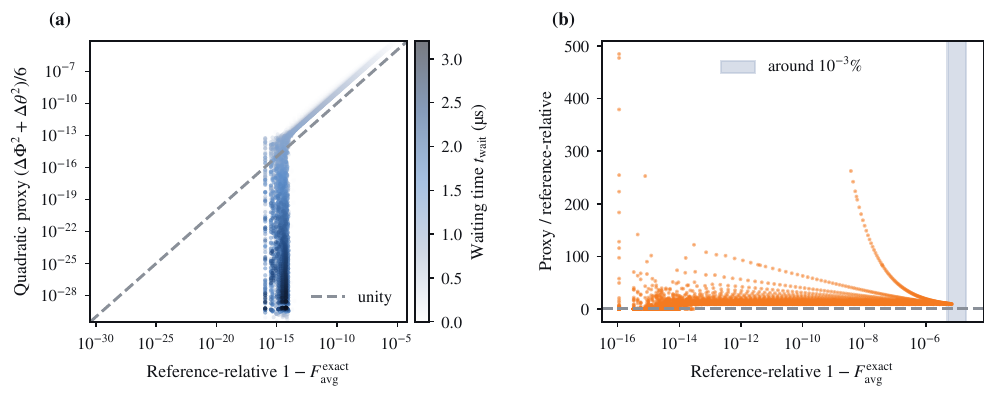}
\caption{Validation of the exact time-ordered reference-relative fidelity calculation.
The proxy and exact expressions are compared over the parameter grid used in Fig.~5. At
grid points where the exact reference-relative infidelity is numerically zero, the ratio
of proxy to exact infidelity is undefined. At the 20 finite grid points where the exact
reference-relative infidelity ranges from $0.5\times10^{-5}$ to $2\times10^{-5}$, the
proxy-to-exact infidelity ratio ranges from 9.27 to 10.3, with a median of 9.72.
Panel~(b) illustrates why the proxy is unsuitable for determining quantitative
waiting-time thresholds.}
\AltText{Two logarithmic comparisons of exact time-ordered reference-relative
infidelity and the small-error proxy over the parameter grid used in Fig. 5.
The finite points in the engineering-target range show that the proxy is
one order of magnitude larger; grid points with numerically zero exact
reference-relative infidelity are excluded from the ratio.}
\label{fig:si_exact_unitary_validation}
\end{figure*}

For interpretation only, a small coherent-error vector satisfies
$|\delta\boldsymbol{\theta}|^2\simeq
\Delta\Phi^2+\Delta\theta^2$, yielding the approximate infidelity proxy
\begin{equation}
1-F_{\mathrm{avg}}^{\mathrm{proxy}}
\simeq\frac{\Delta\Phi^2+\Delta\theta^2}{6}.
\label{eq:si_infidelity_proxy}
\end{equation}
Figure~\ref{fig:si_exact_unitary_validation} shows that, at the 20 finite grid
points with exact reference-relative infidelity between
$0.5\times10^{-5}$ and $2\times10^{-5}$, the proxy-to-exact
infidelity ratio ranges from 9.27 to 10.3, with a median of 9.72.
The phase-mismatch and rotation-error maps therefore remain useful
diagnostics, but quantitative waiting-time thresholds are determined
from the exact reference-relative fidelity rather than this proxy.  

Convergence of the time-ordered propagators was assessed using 600 and 1200 midpoint
intervals per control pulse. Doubling the resolution changes the tested infidelity by
$1.89\times10^{-15}$ in absolute terms. The maximum unitary-norm defects are
$3.22\times10^{-14}$ for BDD and $1.23\times10^{-14}$ for Au. Together with the
comparison between the exact and proxy calculations, these tests indicate that the
difference shown in Fig.~\ref{fig:si_exact_unitary_validation} arises from the two
formulations rather than from time discretization.

\section{Role of auxiliary normalized sensitivity metrics}
\label{sec:si_snr_design}

Projection-noise-normalized Ramsey and Rabi metrics were used only to select acquisition
windows. These metrics assume a unit readout scale and are not experimentally calibrated
single-shot signal-to-noise ratios (SNRs). Because their absolute magnitudes depend on
the extrapolated thermal surface, they are not used to calibrate $G_{\mathrm{eff}}$,
define the contours in Fig.~5, or establish certified timing requirements. Calibration
relies on the 25 measured Ramsey-frequency shifts. The present Ramsey traces provide
comparisons outside the calibration range, whereas the Rabi traces serve as
phenomenological diagnostics.

\section{Details and robustness of the Ramsey fitting procedure}
\label{sec:SI_ramsey_fitting}

This section describes the fitting procedure used to extract the effective detuning
parameter $\Delta f_{\mathrm{Ram}}$ from the Ramsey data and assesses the sensitivity of
the extracted values to the fitting window. Here, $\Delta f_{\mathrm{Ram}}$ represents a
Ramsey-visible effective detuning averaged over the analyzed free-precession window,
rather than an instantaneous or strictly stationary resonance-frequency shift.

\subsection{Fitting model}

For each dataset, the measured signal was converted into a contrast trace using the
ratio of the signal and reference channels. The unheated-reference Ramsey signal was
modeled as a sum of oscillatory components modulated by a stretched-exponential
envelope:
\begin{equation}
\begin{aligned}
C(t)=&\,C_{0}
+\exp\!\left[-\left(\frac{t}{T_{2}^{*}}\right)^{p}\right] \\
&\times
\sum_{i=1}^{N}
\left[
a_{i}\cos\!\left(2\pi f_{i} t\right)
+b_{i}\sin\!\left(2\pi f_{i} t\right)
\right],
\end{aligned}
\label{eq:SI_ramsey_baseline_model}
\end{equation}
where $C_{0}$ is the offset, $T_{2}^{*}$ is the effective decay time, $p$ is the
stretching exponent, and $a_i$, $b_i$, and $f_i$ are the amplitudes and frequencies of
the individual oscillatory components. The number of components included in the fit is
denoted by $N$.

Candidate frequencies for the unheated-reference baseline fit were first estimated using
the fast Fourier transform (FFT) of the full Ramsey trace. Models containing one to
three frequency components were then evaluated, and the final baseline model was
selected using the Bayesian information criterion. The frequencies extracted from this
unheated-reference fit were designated the baseline frequencies $f_i^{(0)}$ for the
corresponding $\pi$-pulse series.

For the heated datasets, the baseline frequencies were held fixed, and a common
effective shift, $\Delta f_{\mathrm{Ram}}$, was introduced:
\begin{equation}
f_i = f_i^{(0)} + \Delta f_{\mathrm{Ram}} ,
\label{eq:SI_common_shift_definition}
\end{equation}
The heated Ramsey traces were then fitted using
Eq.~\eqref{eq:SI_ramsey_baseline_model},
with $f_i \rightarrow f_i^{(0)}+\Delta f_{\mathrm{Ram}}$.
The resulting $\Delta f_{\mathrm{Ram}}$ is a
window-averaged fit estimator that captures the
net spectral displacement in the Ramsey response
under thermal loading.
It serves as a comparative measure of the
magnitude of the Ramsey-visible thermal perturbation,
rather than as a strictly signed estimate of the
intrinsic resonance-frequency shift.
In contrast, $\Delta f_{\mathrm{NV}}(t)$ represents
the instantaneous shift in the time-domain thermal
model.
Even for the most window-stable trace (200 ns/500 ns),
the fitted value is not identified with the
instantaneous shift at the start of the Ramsey
sequence.
The control-error calculation instead integrates
the time-dependent detuning directly.

In the main-text analysis, fitting was performed over the initial 0--400~ns of the
Ramsey trace, whereas FFT-based frequency estimation used the full available trace. This
approach emphasizes the early-time Ramsey response most relevant to the post-heating
perturbation while using the longer trace to improve the stability of
candidate-frequency identification.

\subsection{Fitting-window dependence}

To assess the robustness of the extracted $\Delta f_{\mathrm{Ram}}$, we varied the
fitting window across 0--400~ns, 50--450~ns, 100--500~ns, and 150--550~ns. Because a
time-dependent thermal perturbation accumulates phase during the Ramsey free-precession
interval, the fitted value represents an effective detuning averaged over the analyzed
window. Its dependence on the fitting window therefore indicates how reliably an
averaged detuning can be assigned to each drive condition.

We quantified this robustness using the mean effective detuning $\langle \Delta
f_{\mathrm{Ram}} \rangle$, the standard deviation across fitting windows
$\sigma_{\mathrm{win}}$, and the mean fitting uncertainty $\langle \sigma_{\mathrm{fit}}
\rangle$, as summarized in Table~\ref{tab:detuning_window_dependence}. We also
calculated the dimensionless robustness index
\begin{equation}
    R =
    \frac{\sigma_{\mathrm{win}}}
    {\langle \sigma_{\mathrm{fit}} \rangle}.
    \label{eq:window_robustness_index}
\end{equation}
This index does not establish whether the physical detuning is stationary. Instead, it
quantifies whether variation in the window-averaged detuning exceeds the statistical
uncertainty of the individual fits. When $R<1$, the variation across fitting windows is
smaller than the mean fitting uncertainty; when $R>1$, the extracted average detuning
is more sensitive to the choice of fitting window than the individual-fit uncertainties
alone would suggest.

\begin{table}[tbp]
\caption{
Fitting-window robustness metrics for five conditions. The 200~ns nominal $\pi$-pulse
condition with a 500~ns wait is the most stable, with $R=0.13$. Short-wait conditions
exhibit $R>1$, with the largest listed window dependence for the 300~ns condition with a
30~ns wait. }
\AltText{Five Ramsey fitting-window comparisons show average detuning,
window-to-window spread, fitting uncertainty, and robustness index.
Only the nominal 200-nanosecond pi-pulse series with a
500-nanosecond wait has an index below one; it is the most stable
window-averaged descriptor, not a thermal calibration point.}
\label{tab:detuning_window_dependence}
\resizebox{\columnwidth}{!}{%
\begin{tabular}{cccccc}
\hline\hline
$\tau_{\pi}^{\mathrm{nom}}$ (ns) & $t_{\mathrm{wait}}$ (ns)
& $\langle \Delta f_{\mathrm{Ram}} \rangle$ (MHz)
& $\sigma_{\mathrm{win}}$ (MHz)
& $\langle \sigma_{\mathrm{fit}} \rangle$ (MHz)
& $R$ \\
\hline
200 & 30  & $-0.292$ & $0.654$ & $0.117$ & $5.58$ \\
200 & 500 & $ 0.080$ & $0.007$ & $0.051$ & $0.13$ \\
300 & 30  & $-0.517$ & $1.247$ & $0.184$ & $6.80$ \\
50  & 30  & $-0.293$ & $0.256$ & $0.089$ & $2.87$ \\
50  & 500 & $-0.020$ & $0.124$ & $0.085$ & $1.46$ \\
\hline\hline
\end{tabular}
}
\end{table}

The results indicate that the robustness of the extracted effective detuning varies
across drive conditions. The 200~ns condition with a 500~ns wait yields the most stable
estimate, with $\sigma_{\mathrm{win}}=0.007~\mathrm{MHz}$ and $R=0.13$. Because the
variation across fitting windows is smaller than the mean fitting uncertainty, this
condition provides the most robust window-averaged detuning estimate in the present
analysis. It does not, however, constitute an absolute thermal calibration point.

By contrast, the short-wait conditions exhibit substantially
greater window dependence:
$R=2.87$, $5.58$, and $6.80$ for the 50, 200, and
300~ns nominal $\pi$-pulse conditions, respectively,
each with a 30~ns waiting time. In this
short-wait regime, the extracted average detuning depends strongly on the analyzed
Ramsey window. These estimates should therefore not be treated as unique representative
detunings without accounting for the window dependence as an additional source of
uncertainty.

The heated datasets with $R>1$---the 50~ns/30~ns, 50~ns/500~ns,
200~ns/30~ns, and 300~ns/30~ns conditions---are therefore excluded
from the quantitative thermal-detuning comparison in the main text.
These datasets instead illustrate the sensitivity of the
effective-shift estimate to the fitting window.
The within-window fitting uncertainties reported in
Table~\ref{tab:detuning_window_dependence} do not include
$\sigma_{\mathrm{win}}$.

One possible physical explanation for this fitting-window dependence
is that the thermally induced detuning changes appreciably during
the Ramsey free-precession interval immediately after microwave
heating.
This effect may be particularly relevant to the 50~ns condition,
which uses the highest input power.
Under these conditions, the Ramsey signal can still be fitted
using the effective common-shift model, but the resulting
$\Delta f_{\mathrm{Ram}}$ should be interpreted as a
fitting-window-dependent average rather than a unique,
time-independent shift.

\begin{figure*}[!tbp]
\centering
\includegraphics[width=\AIPFullFigureWidth]
{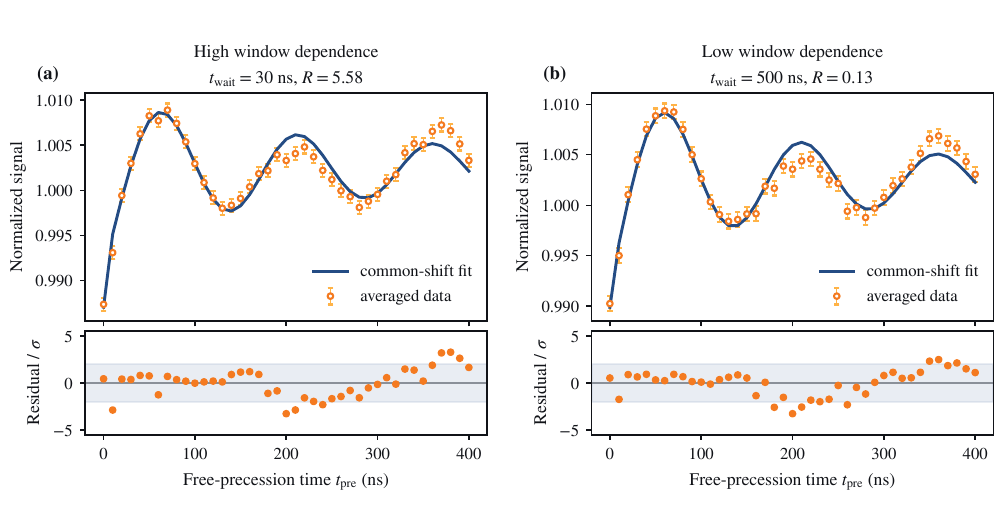}
\caption{Representative Ramsey fits and normalized residuals for
(a) the 200~ns/30~ns condition, which exhibits strong fitting-window dependence
($R=5.58$), and (b) the 200~ns/500~ns condition, which exhibits low fitting-window
dependence ($R=0.13$). In each column, the upper panel shows the fit, and the lower
panel shows the normalized residuals. Both conditions are fitted over the common
0--400~ns window. Window stability is classified using the operational criterion $R<1$,
rather than visual residual patterns or an additional goodness-of-fit threshold.}
\AltText{Panel (a) shows a window-unstable short-wait Ramsey fit above its
normalized residuals, and panel (b) shows the corresponding window-stable
long-wait fit and residuals. Only the long-wait case meets the predefined
fitting-window stability criterion.}
\label{fig:si_ramsey_residual_examples}
\end{figure*}

\begin{figure*}[!tbp]
    \centering
    \begin{minipage}[t]{\AIPHalfFigureWidth}
    \centering
    \includegraphics[width=\linewidth]{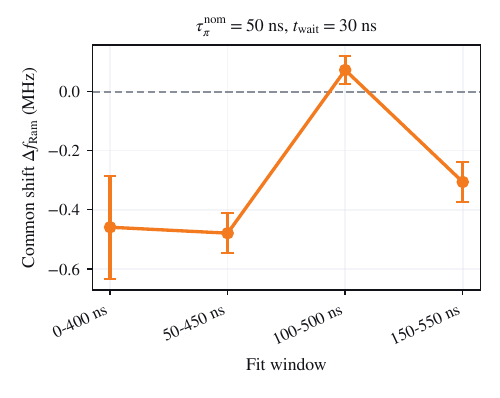}
    {\footnotesize\textbf{(a)} 30~ns wait.\par}
    \end{minipage}
    \hspace{0.03in}
    \begin{minipage}[t]{\AIPHalfFigureWidth}
    \centering
    \includegraphics[width=\linewidth]{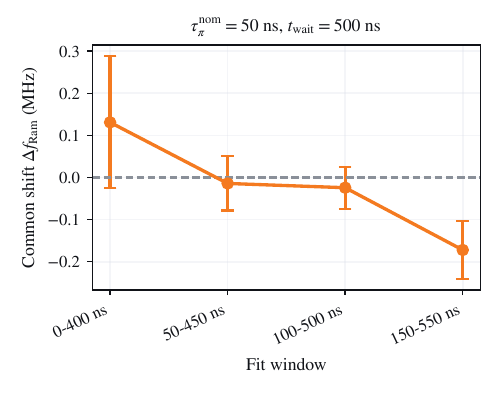}
    {\footnotesize\textbf{(b)} 500~ns wait.\par}
    \end{minipage}
    \caption{
    Fitting-window dependence of the extracted detuning for the 50~ns nominal $\pi$-pulse
series: (a) 30~ns wait and (b) 500~ns wait. The 30~ns-wait condition shows strong
variation, whereas the 500~ns-wait condition retains a smaller but appreciable
variation. Both conditions exhibit fitting-window dependence consistent with a
time-dependent transient response. }
    \AltText{Two labeled line plots of the extracted Ramsey common shift versus
Ramsey fitting window for the $\tau_{\pi}^{\mathrm{nom}}=50$~ns series:
panel (a) is the 30~ns wait and panel (b) is the 500~ns wait. Both
conditions vary with window choice, showing persistent fitting-window
dependence and failing the predefined window-stability criterion.}
    \label{fig:SI_ramsey_window_scan_50ns}
\end{figure*}

\begin{figure*}[!tbp]
    \centering
    \begin{minipage}[t]{\AIPHalfFigureWidth}
    \centering
    \includegraphics[width=\linewidth]{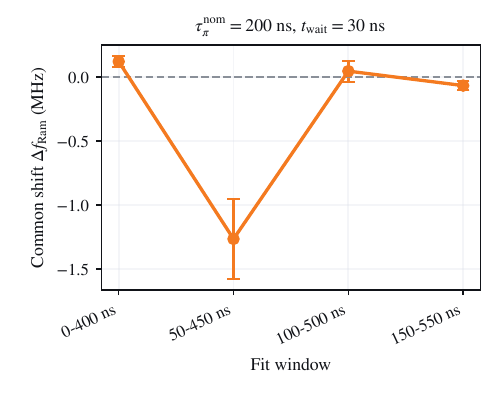}
    {\footnotesize\textbf{(a)} 30~ns wait.\par}
    \end{minipage}
    \hspace{0.03in}
    \begin{minipage}[t]{\AIPHalfFigureWidth}
    \centering
    \includegraphics[width=\linewidth]{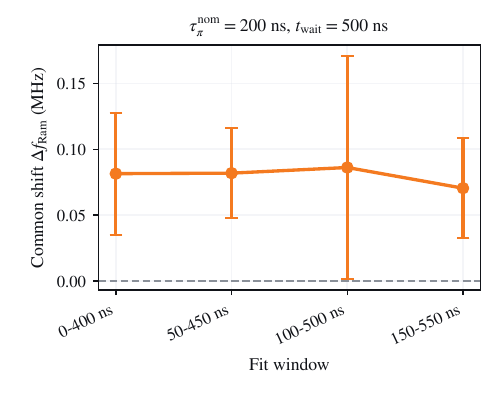}
    {\footnotesize\textbf{(b)} 500~ns wait.\par}
    \end{minipage}
    \caption{
    Fitting-window dependence of the extracted detuning for the 200~ns nominal $\pi$-pulse
series: (a) the 30~ns-wait condition exhibits strong variation, including one markedly
shifted estimate; (b) the 500~ns-wait condition exhibits substantially less variation
and provides a more stable window-averaged detuning estimate. }
    \AltText{Two labeled line plots compare the nominal 200-nanosecond pi-pulse
series across Ramsey fitting windows: panel (a) is the 30-nanosecond wait and panel (b)
is the 500-nanosecond wait. The 30-nanosecond-wait condition shows strong variation
across fitting windows, whereas the 500-nanosecond-wait condition is substantially more
stable but does not establish a thermal
calibration.}\label{fig:SI_ramsey_window_scan_200ns}
\end{figure*}

\begin{figure}[!tbp]
    \centering
    \includegraphics[width=\AIPHalfFigureWidth]{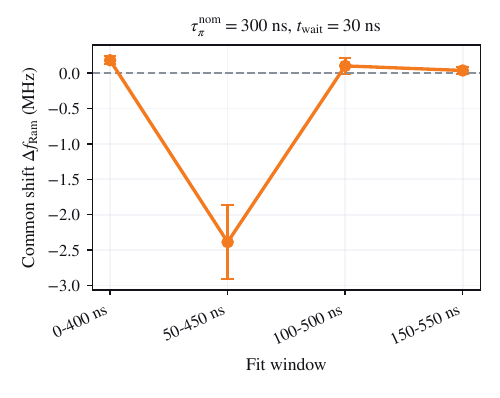}
    \caption{
    Fitting-window dependence of the extracted detuning for the 300~ns nominal $\pi$-pulse
series at a 30~ns wait. The substantial variation indicates that a single
window-averaged common-shift estimate is not robust for this condition. }
    \AltText{Line plot of the extracted Ramsey common shift versus fitting
window for the nominal 300-nanosecond pi-pulse series at a 30-nanosecond
wait. The large excursion at an intermediate fitting window demonstrates
strong fitting-window dependence and excludes this short-wait condition
from quantitative thermal-detuning comparison.}
    \label{fig:SI_ramsey_window_scan_300ns}
\end{figure}

The two 200~ns conditions further illustrate the distinction between fitting-window
stability and the magnitude or sign of the fitted shift.
Between the 30~ns- and 500~ns-wait conditions,
$\sigma_{\mathrm{win}}$ decreases from 0.654 to 0.007~MHz,
while $R$ decreases from 5.58 to 0.13.
These changes indicate that the Ramsey-visible average detuning
is much more robust to the fitting-window choice after the longer
wait; they do not establish a signed cooling trend in
$\Delta f_{\mathrm{Ram}}$.
Representative Ramsey fits and residuals are shown in
Fig.~\ref{fig:si_ramsey_residual_examples}.
The fitting-window dependence for the 50, 200, and 300~ns
series is shown in
Figs.~\ref{fig:SI_ramsey_window_scan_50ns},
\ref{fig:SI_ramsey_window_scan_200ns}, and
\ref{fig:SI_ramsey_window_scan_300ns}, respectively.

Overall, these results show that $\Delta f_{\mathrm{Ram}}$ is best interpreted as a
practical, window-averaged descriptor of the Ramsey-visible thermal perturbation. The
strong fitting-window dependence of the 200~ns/30~ns trace limits its use to qualitative
characterization of the transient. Although the 200~ns/500~ns trace is more stable
across fitting windows, its uncertainty does not support validation of the short-pulse
model. Neither trace is used to recalibrate $G_{\mathrm{eff}}$, $C_{\mathrm{th}}$, or
$\tau_{\mathrm{th}}$.

\section{Published-grid effective-conductance constraint and short-pulse comparison}
\label{sec:SI_Geff_calibration}

\subsection{Published Ramsey data set and observation model}

The calibration uses 25 BDD Ramsey shifts reported by Ohkuma
\textit{et al.}\cite{Ohkuma2026} across five transmitted microwave powers and five
heating durations. In that study, microwave power was monitored downstream of the PCB,
whereas in the present measurements it was measured immediately before the BDD antenna.
For the conditional calibration below, the published transmitted-power values are used
as the $P$ coordinate in the accepted-power term $\eta P$.
This identification assumes equivalence between the two power reference planes,
which has not been independently established.

The published study provides tabulated FFT-derived shifts and their error bars,
but not the underlying 25 raw Ramsey waveforms. These values are listed in
Table~\ref{tab:si_ohkuma_grid}. The available observations therefore constrain
a Ramsey-visible effective endpoint response rather than an instantaneous
local temperature.
\begin{table*}[!tbp]
\centering
\caption{Published BDD Ramsey frequency shifts used for calibration, in MHz.
Values in parentheses are the reported 95\% confidence-interval half-widths. The
standard deviations used in the weighted fit were calculated as $\sigma=h/1.96$, where
$h$ is the reported half-width.}
\AltText{Five-by-five table of published BDD Ramsey frequency shifts used for
calibration versus transmitted microwave power and heating duration. Shifts generally
increase with power and duration; one low-power two-microsecond value is slightly
negative within a large uncertainty.}
\label{tab:si_ohkuma_grid}
\begin{tabular}{c|ccccc}
\hline
$P$ (W) $\backslash$ $\tau_{\mathrm{heat}}$ ($\mu$s) & 2 & 4 & 6 & 8 & 10 \\
\hline
0.1603 & $-0.013(0.188)$ & $0.052(0.215)$ & $0.180(0.161)$ & $0.301(0.225)$ & $0.329(0.136)$ \\
0.5176 & $0.223(0.161)$ & $0.328(0.234)$ & $0.384(0.206)$ & $0.428(0.179)$ & $0.806(0.161)$ \\
1.0544 & $0.295(0.120)$ & $0.308(0.128)$ & $0.528(0.136)$ & $0.714(0.144)$ & $0.911(0.153)$ \\
1.5205 & $0.308(0.144)$ & $0.357(0.153)$ & $0.651(0.144)$ & $0.718(0.153)$ & $0.985(0.161)$ \\
1.7701 & $0.404(0.128)$ & $0.408(0.144)$ & $0.658(0.197)$ & $0.758(0.215)$ & $1.009(0.206)$ \\
\hline
\end{tabular}
\end{table*}

For each condition, we use the 3.05~GHz accepted-power fraction defined above,
$\eta=\eta_{\mathrm acc}(3.05~\mathrm{GHz})=0.776$. The assumed nonnegative model mean
is
\begin{equation}
\mu_{\mathrm{Ram}}(P,\tau_{\mathrm{heat}})
=
|\kappa_T|\frac{\eta P}{G_{\mathrm{eff}}}
\left[
1-\exp\left(
-\frac{G_{\mathrm{eff}}\tau_{\mathrm{heat}}}{C_{\mathrm{th}}}
\right)
\right].
\label{eq:si_ohkuma_endpoint}
\end{equation}

The reported $\Delta f_{\mathrm{Ram}}$ values are treated as signed, noisy observations
of this nonnegative mean. For 24 of the 25 measured shifts, equating
$\mu_{\mathrm{Ram}}$ with $\Delta f_{\mathrm{Ram}}$ yields a unique positive solution
for $G_{\mathrm{eff}}$. The point at $-0.013$~MHz has no positive pointwise solution,
but its signed value and reported uncertainty are retained in all global fits. For every
positive pointwise solution, the logarithmic sensitivity
$|\partial\ln\mu_{\mathrm{Ram}}/\partial\ln G_{\mathrm{eff}}|$ exceeds 0.999962. Thus,
these solutions do not lie in the short-time regime in which the endpoint response
becomes insensitive to $G_{\mathrm{eff}}$.

\subsection{Positive model comparison and selected surface}

We compare constant, power-only, duration-only, separable, and interaction models. The
constraint $G_{\mathrm{eff}}>0$ is enforced by fitting $\ln G_{\mathrm{eff}}$. Defining
$x=\ln(P/P_0)$ and $y=\ln(\tau_{\mathrm{heat}}/\tau_0)$, with $P_0=1~\mathrm{W}$ and
$\tau_0=6~\mu\mathrm{s}$, the five candidate models are
\begin{equation}
\ln G_{\mathrm{eff}}=
\begin{cases}
\ln G_0, & \text{constant},\\
\ln G_0+b_Px, & \text{power only},\\
\ln G_0+b_ty, & \text{duration only},\\
\ln G_0+b_Px+b_ty, & \text{separable},\\
\ln G_0+b_Px+b_ty+b_{Pt}xy, & \text{interaction}.
\end{cases}
\label{eq:si_geff_candidate_models}
\end{equation}
The \emph{separable} model represents the product of independent power- and
duration-dependent power laws, without the cross term $xy$. This candidate
model has the form
\begin{equation}
G_{\mathrm{eff}}(P,\tau_{\mathrm{heat}})
=
G_0
\left(\frac{P}{1~\mathrm{W}}\right)^{b_P}
\left(\frac{\tau_{\mathrm{heat}}}{6~\mu\mathrm{s}}\right)^{b_t}.
\label{eq:si_geff_surface}
\end{equation}

For each model, the weighted residual sum of squares is
\begin{equation}
\chi^2=
\sum_{i=1}^{n}
\left[
\frac{
\mu_{\mathrm{Ram},i}
-
\Delta f_{\mathrm{Ram},i}
}{
\sigma_i
}
\right]^2,
\label{eq:si_chi2}
\end{equation}
where $n=25$ and $\sigma_i=h_i/1.96$. For a model with $k$ fitted parameters, the
small-sample-corrected Akaike information criterion is
\begin{equation}
\mathrm{AICc}=\chi^2+2k+\frac{2k(k+1)}{n-k-1}.
\label{eq:si_aicc_definition}
\end{equation}
The reduced chi-square is defined as $\chi_\nu^2=\chi^2/(n-k)$, and
$\Delta\mathrm{AICc}$ is the difference between a model's AICc and the minimum AICc
among the candidate models.

The leave-one-condition-out (LOO) weighted root-mean-square error is
\begin{equation}
\mathrm{RMSE}_{\mathrm{LOO}}
=
\left[
\frac{1}{n}
\sum_{i=1}^{n}
\left(
\frac{
\hat{\mu}_{\mathrm{Ram},-i}
(P_i,\tau_{\mathrm{heat},i})
-
\Delta f_{\mathrm{Ram},i}
}{
\sigma_i
}
\right)^2
\right]^{1/2},
\label{eq:si_loo_rmse}
\end{equation}
where $\hat{\mu}_{\mathrm{Ram},-i} (P_i,\tau_{\mathrm{heat},i})$ is the predicted mean
response from a refitted model that excludes condition $i$. Lower AICc values indicate stronger relative model support, whereas lower LOO weighted RMSE values indicate better
held-out predictive performance within the published 25-condition grid.

\begin{table*}[!tbp]
\centering
\caption{Weighted comparison of global models fitted to the published 25-point Ramsey
dataset.}
\AltText{Five candidate positive conductance models are compared by reduced
chi square, corrected Akaike information criterion, and leave-one-out weighted
root-mean-square error. The separable model ranks first, closely followed in
AICc by the interaction model.}
\label{tab:si_ohkuma_model_comparison}
\begin{tabular}{lccccc}
\hline
Model & Parameters & Reduced $\chi^2$ & AICc & $\Delta$AICc & LOO weighted RMSE \\
\hline
Separable & 3 & 1.105 & 31.45 & 0 & 1.158 \\
Interaction & 4 & 1.063 & 32.31 & 0.8654 & 1.289 \\
Duration only & 2 & 3.906 & 94.39 & 62.94 & 2.045 \\
Power only & 2 & 7.972 & 187.9 & 156.4 & 2.924 \\
Constant & 1 & 10.27 & 248.5 & 217.1 & 3.300 \\
\hline
\end{tabular}
\end{table*}

The separable model achieves the lowest AICc (31.45) and
LOO weighted RMSE (1.158) among the five candidate models
(Table~\ref{tab:si_ohkuma_model_comparison}).
It is therefore selected as the primary effective-conductance surface.
The interaction model remains competitive by AICc
($\Delta\mathrm{AICc}=0.8654<2$), but has a higher
LOO weighted RMSE (1.289) and requires one additional parameter.
It is consequently retained only in the short-pulse
model-form uncertainty envelope.
The selected separable model has parameters
$G_0=0.1090~\mathrm{W/K}$,
$b_P=0.5807\pm0.0574$, and
$b_t=-0.8277\pm0.0802$.
The standard error of $\ln G_0$ is 0.0365,
and the model contains exactly three free parameters.

The negative value of $b_t$ represents an empirical duration
dependence in the one-node model projection and should not
be interpreted as a literal time dependence of the device's
physical thermal conductance.
No geometric area is inferred from $G_{\mathrm{eff}}$,
which remains an effective conductance parameter of the
one-node model throughout the analysis.

\subsection{Short-pulse comparison outside the calibration range}

\begin{figure}[!tbp]
\centering
\includegraphics[width=\linewidth]
{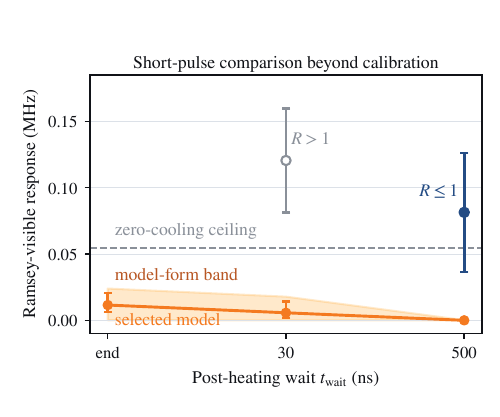}
\caption{Short-pulse comparison outside the calibration range for the present
200 ns, 0.0917 W condition. The selected-model interval and model-form band are compared
with the 30 and 500 ns Ramsey descriptors. This comparison does not recalibrate or
validate the one-node model.}
\AltText{Single-panel comparison of model-estimated and measured Ramsey shifts
for a 200-nanosecond heating pulse. The 30-nanosecond point fails the
fitting-window criterion, while the uncertain 500-nanosecond point does not test the
near-zero short-pulse extrapolation.}
\label{fig:si_short_pulse_diagnostic}
\end{figure}

Under the reference-plane assumption adopted for the published-grid
calibration, the present 0.0917 W, 200 ns condition lies below both
the minimum power (0.160 W) and the minimum heating duration
(2~$\mu$s) in the published calibration dataset.
This condition is therefore excluded from the fit and cannot
serve as an in-range validation or calibration point.
The extrapolated model response is compared with the present
Ramsey measurements in Fig.~\ref{fig:si_short_pulse_diagnostic}.

\begin{table*}[!tbp]
\centering
\caption{
Selected-model estimate outside the calibration range and comparison with the present
200 ns Ramsey measurements. Observed values are common-shift estimates obtained using
the 0--400 ns fitting window adopted in the main analysis. The robustness index $R$ is
derived from the four-window analysis summarized in Table~S4. Intervals account only for
selected-model parameter covariance.}
\label{tab:si_200ns_diagnostic}
\begin{tabular}{ccccc}
\hline
Wait (ns) & Model median (MHz) & Model 95\% interval (MHz) &Observed (MHz) & $R$ \\
\hline
0 & 0.0116 & 0.00601--0.0205 & -- & -- \\
30  & 0.00570
    & 0.00153--0.0142
    & $0.121 \pm 0.039$
    & 5.58 \\

500 & $9.00\times10^{-8}$
    & $7.5\times10^{-13}$--$4.57\times10^{-5}$
    & $0.081 \pm 0.045$
    & 0.13 \\
\hline
\end{tabular}
\end{table*}

As shown in Table~\ref{tab:si_200ns_diagnostic}, $R>1$ precludes quantitative use
of the 30~ns descriptor, which provides only a qualitative indication of
the transient response. Although the 500 ns descriptor is
stable across fitting windows, its two-standard-deviation interval includes a near-zero
shift, and its point estimate lies 1.82 standard deviations above the selected-model
median. The comparison is therefore inconclusive. It neither validates the short-pulse
extrapolation nor contributes to parameter estimation.

\subsection{Extrapolative propagation and conductance-scale sensitivity}

The continuous BDD timing grid spans nominal pulse durations
$\tau_{\pi}^{\mathrm{nom}}=45$--$350~\mathrm{ns}$, extending the
analysis beyond the published Ramsey calibration range.
The corresponding power schedule is piecewise linear in
$x=\ln[\tau_{\pi}^{\mathrm{nom}}/(1~\mathrm{ns})]$ and
$y=\ln[P_{\mathrm{in}}/(1~\mathrm{W})]$, passing exactly
through the four incident-power values measured immediately
before the BDD antenna at 50, 82, 200, and 300 ns.
Between 50 and 300 ns, adjacent measured points define
the interpolation segments.
Below 50 ns and above 300 ns, the log--log relation is
extrapolated using the slopes of the 50--82 ns and
200--300 ns segments, respectively.
This extrapolation of the power schedule beyond its
measured endpoints is distinct from extrapolation of
the thermal-response model beyond the published Ramsey
calibration range.

Using this power schedule, the selected thermal model
gives extrapolated $G_{\mathrm{eff}}$ values of
9.54, 3.52, 0.454, and 0.227~W/K at nominal pulse
durations of 50, 82, 200, and 300~ns, respectively.
The corresponding derived timescales,
$C_{\mathrm{th}}/G_{\mathrm{eff}}$, are
0.00202, 0.00548, 0.0424, and 0.0848~$\mu$s.
These values are conditional model extrapolations,
not independently measured relaxation times.

For the conductance-scale sensitivity analysis, the multiplier $\xi$ is defined as
\begin{equation}
G_{\mathrm{eff}}^{(\xi)}(P,\tau_{\mathrm{heat}})
=
\xi\,G_{\mathrm{eff}}^{\mathrm{nom}}
(P,\tau_{\mathrm{heat}}),
\label{eq:si_xi_Geff_definition}
\end{equation}
with $C_{\mathrm{th}}$, accepted power, the current-to-Rabi conversion, and all other
model inputs held fixed. Each value of $\xi$ is propagated through the full thermal
transient and the exact time-ordered control propagators.

\begin{figure*}[!tbp]
\centering
\begin{minipage}[t]{\AIPHalfFigureWidth}
\centering
\includegraphics[width=\linewidth]{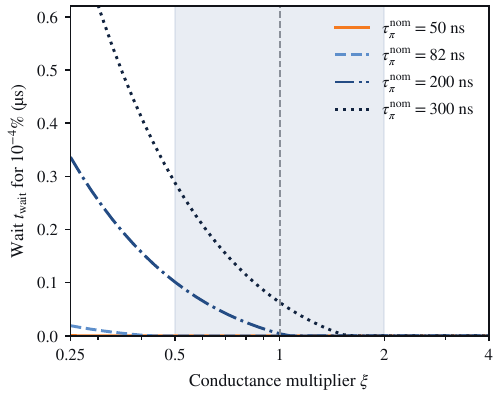}
{\footnotesize\textbf{(a)} Nominal model crossing versus $G_{\mathrm{eff}}$ multiplier $\xi$.\par}
\end{minipage}
\hspace{0.03in}
\begin{minipage}[t]{\AIPHalfFigureWidth}
\centering
\includegraphics[width=\linewidth]{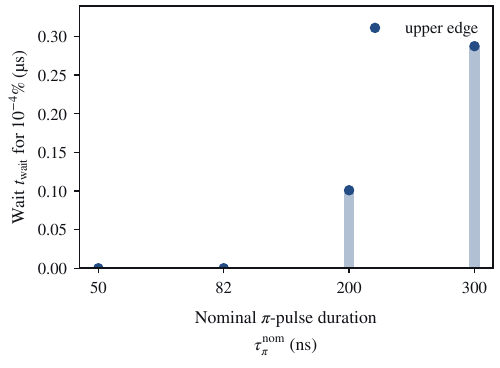}
{\footnotesize\textbf{(b)} Crossing range for $0.5\leq\xi\leq2$.\par}
\end{minipage}
\caption{Sensitivity of the nominal one-node model crossing to
multiplicative changes in effective conductance, evaluated using the exact-unitary
calculation. Each curve is obtained by propagating the scaled conductance through the
full thermal transient and exact control propagators. The resulting range represents a
deterministic sensitivity analysis, not a confidence interval or a certified operating
band.}
\AltText{
Two conductance-sensitivity plots show how the nominal one-node model crossings change
under multiplicative scaling of the effective conductance. The left panel shows the
crossing versus conductance multiplier over the broader sweep from 0.25 to 4, with the
nominal value at one and the 0.5--2 sensitivity range highlighted. The right panel
summarizes the corresponding crossing range over $0.5\le\xi\le2$. These are
deterministic sensitivity results, not confidence intervals.}
\label{fig:SI_lambda_boundary_combined}
\end{figure*}

Under the nominal one-node model ($\xi=1$), the
$10^{-4}\%$ crossing ranges from zero to
0.107~$\mu$s across the full BDD timing grid.
When $G_{\mathrm{eff}}$ is scaled by $\xi$,
finite crossings persist throughout the tested range,
as shown in Fig.~\ref{fig:SI_lambda_boundary_combined}.
These results characterize the sensitivity of the
model-predicted crossing to the effective-conductance
scale rather than establishing a confidence interval
or a certified operating boundary.
Uncertainty in the reference-plane mapping and model
form is not captured by $\xi$ and must be assessed
separately.

\section{Amplitude-induced rotation-angle error}
\label{sec:SI_amplitude_induced_error}

This section examines a secondary thermal error mechanism arising from microwave-antenna
self-heating. The physical sequence considered is
\begin{equation}
\Delta T
\rightarrow \Delta\rho_{\mathrm BDD}
\rightarrow \Delta Z_{\mathrm ant}
\rightarrow \Delta I
\rightarrow \Delta\Omega_R
\rightarrow \Delta\theta_{\mathrm amp},
\end{equation}
where $\Delta T$ is the single-node temperature-rise coordinate,
$\rho_{\mathrm{BDD}}$ is the BDD resistivity,
$Z_{\mathrm{ant}}$ is the effective antenna impedance,
$I$ is the effective antenna current,
$\Omega_{\mathrm{R}}$ is the Rabi angular frequency, and
$\Delta \theta_{\mathrm{amp}}$ is the resulting rotation-angle error.

\subsection{Temperature-dependent antenna current and pulse area}

Following the definitions in
Sec.~\ref{sec:SI_current_to_rabi_calibration}, the effective RMS
current during a 3.00~GHz control pulse at antenna temperature $T$ is
\begin{equation}
I_{\mathrm{c}}(T)
=
\left[
\frac{
P_{\mathrm{in}}
\eta_{\mathrm{acc,c}}
}{
\mathrm{Re}\,Z_{\mathrm{ant,c}}(T)
}
\right]^{1/2},
\label{eq:SI_I_expand}
\end{equation}
where $\eta_{\mathrm{acc,c}}=1-|S_{11}(3.00~\mathrm{GHz})|^2$ is determined from the
measured small-signal VNA trace and held fixed. The reduced-order model does not account
for temperature-dependent changes in the reflection coefficient.
At fixed $P_{\mathrm{in}}$ and $\eta_{\mathrm{acc,c}}$, the temperature dependence of
$I_{\mathrm{c}}$ therefore enters through $\mathrm{Re}\,Z_{\mathrm{ant,c}}(T)$,
giving the current ratio relative to $T_0$:
\begin{equation}
\frac{I_{\mathrm{c}}(T)}{I_{\mathrm{c}}(T_0)}
=
\left[
\frac{\mathrm{Re}\,Z_{\mathrm{ant,c}}(T_0)}
{\mathrm{Re}\,Z_{\mathrm{ant,c}}(T)}
\right]^{1/2}.
\label{eq:SI_I_ratio}
\end{equation}
This temperature-dependent current determines the Rabi angular frequency
through the calibrated conversion factor $k_t^\ast$:
$\Omega_{\mathrm{R}}(T)=2\pi k_t^\ast I_{\mathrm{c}}(T)$.
The resulting rotation angle is obtained by integrating this angular
frequency over the control-pulse duration:
\begin{equation}
\theta
=
\int_0^{\tau_{\mathrm{ctrl}}}
\Omega_{\mathrm{R}}[T(t)]\,dt,
\label{eq:SI_theta_integral}
\end{equation}
where $T(t)$ is determined by the lumped thermal model during the
3.00~GHz control pulse.

\subsection{Two-pulse definition of the amplitude-induced error}

The amplitude-induced error is evaluated by comparing two 3.00~GHz
control pulses: a reference pulse initiated at $T_0$ and an otherwise
identical pulse applied after microwave heating.
The reference pulse produces a rotation angle $\theta_1$.
For the heated condition, a 3.05~GHz pulse first generates a
thermal state using the measured accepted-power fraction at the
heating frequency.
After a waiting time $t_{\mathrm{wait}}$, the antenna temperature
is $T_{\mathrm{pre}}(t_{\mathrm{wait}})$, and the subsequent
3.00~GHz control pulse produces a rotation angle $\theta_2$.
Within the one-node model, this temperature also serves as the
NV-relevant temperature at the start of the probe pulse; the
antenna and NV temperatures are not represented by independent
thermal nodes.
The difference between the two rotation angles defines the
amplitude-induced error:
\begin{equation}
\Delta\theta_{\mathrm amp}
=
\left|\theta_1-\theta_2\right|,
\end{equation}
which quantifies the difference in rotation angle caused by the thermally modified
antenna current during the second pulse, including the effect of its elevated initial
temperature.

\subsection{Temperature-rise multiplier sensitivity analysis}

To assess the magnitude of the material-property-induced error relative to the
detuning-induced error, we introduce a temperature-rise multiplier $M$. This multiplier
scales only the BDD-antenna temperature rise used to evaluate material-property
variations:
\begin{equation}
T_{\mathrm{pre}}^{(M)}
=
T_0
+
M
\left[
T_{\mathrm{pre}}(t_{\mathrm{wait}})
-
T_0
\right].
\label{eq:SI_Tpre_scaled}
\end{equation}
The scaled temperature $T_{\mathrm pre}^{(M)}$ initializes the material-property branch
for the second control pulse. The resulting temperature-dependent BDD resistivity,
antenna current, and pulse area are then evaluated. This scaling does not modify the
detuning branch or introduce a second thermal node.

The corresponding material-property-induced rotation-angle error is
\begin{equation}
\Delta\theta_{\mathrm{amp}}
\left(
M;\tau_{\pi}^{\mathrm{nom}},t_{\mathrm{wait}}
\right)
=
\left|
\theta_1
-
\theta_2
\left(
T_{\mathrm{pre}}^{(M)}
\right)
\right|,
\label{eq:SI_dtheta_amp_scaled}
\end{equation}
where $\theta_1$ is the nominal rotation angle and $\theta_2$ accounts for
temperature-dependent changes in the antenna current.

By contrast, the detuning-induced rotation-axis error is evaluated without applying the
multiplier:
\begin{equation}
\Delta\theta
\left(
\tau_{\pi}^{\mathrm{nom}},t_{\mathrm{wait}}
\right)
=
2
\tan^{-1}
\left(
\frac{
\left|
\Delta\omega_{\mathrm{th}}
\right|
}{
\Omega_{\mathrm{R}}
}
\right),
\label{eq:SI_dtheta_axis}
\end{equation}
where
\begin{equation}
\Delta\omega_{\mathrm{th}}
=
2\pi\kappa_T
\left[
T_{\mathrm{pre}}(t_{\mathrm{wait}})
-
T_0
\right].
\label{eq:SI_thermal_detuning_stress_test}
\end{equation}
Thus, $M$ modifies only the material-property-induced error channel; it does not alter
the detuning associated with the NV-relevant temperature.

To compare the two errors under identical operating conditions,
we first calculate their ratio at each
$(\tau_{\pi}^{\mathrm{nom}},t_{\mathrm{wait}})$ point
before taking the maximum over the parameter grid.
Points with $\Delta\theta\leq10^{-10}\,\mathrm{rad}$
are excluded to avoid division by values dominated
by numerical roundoff as $\Delta\theta\rightarrow0$.
The maximum same-operating-point ratio is defined as
\begin{equation}
R_{\max}(M)=
\max_{(\tau_{\pi}^{\mathrm{nom}},t_{\mathrm{wait}}):\,
\Delta\theta>10^{-10}\,\mathrm{rad}}
\frac{
\Delta\theta_{\mathrm{amp}}
\left(M;\tau_{\pi}^{\mathrm{nom}},t_{\mathrm{wait}}\right)
}{
\Delta\theta
\left(\tau_{\pi}^{\mathrm{nom}},t_{\mathrm{wait}}\right)
}.
\label{eq:SI_pointwise_ratio_max}
\end{equation}
The numerator and denominator are therefore evaluated
at the same $(\tau_{\pi}^{\mathrm{nom}},t_{\mathrm{wait}})$
point before maximization.
The crossing multiplier is defined by
$R_{\max}(M_{\mathrm{cross}})=1$.
The reported maximum and crossing remain unchanged
under reasonable variations of the numerical threshold.

\subsection{Numerical comparison for the present BDD antenna}

\begin{figure*}[!tbp]
    \centering
    \includegraphics[width=\AIPHalfFigureWidth]
    {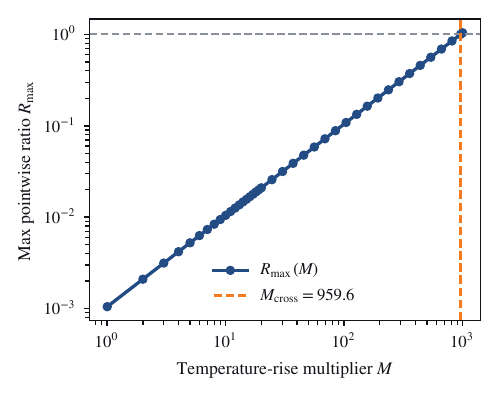}
    \caption{
Maximum same-operating-point ratio, $R_{\max}(M)$, of the amplitude-induced
rotation-angle error to the unscaled detuning-induced rotation-axis error. Both errors
are evaluated at the same $(\tau_{\pi}^{\mathrm{nom}},t_{\mathrm{wait}})$ point before
the maximum is taken over the grid. Under the nominal thermal condition,
$R_{\max}(1)=1.05\times10^{-3}$, and the ratio reaches unity only at the artificial
temperature-rise multiplier $M_{\mathrm{cross}}\simeq9.60\times10^{2}$. This multiplier
analysis is a deterministic sensitivity test, not an experimental uncertainty bound. }
    
    \AltText{
Log-log plot of the maximum same-operating-point ratio between the amplitude-induced
rotation-angle error and the detuning-induced rotation-axis error versus the
temperature-rise multiplier. The nominal ratio is approximately 0.00105 at a multiplier
of one and increases monotonically, reaching unity near a multiplier of 960. Horizontal
and vertical dashed lines indicate unity and the crossing multiplier, respectively.}
    \label{fig:amplitude_detuning_comparison_si}
\end{figure*}

The same Ohkuma-calibrated one-node thermal model
used for the thermal-error maps gives
$R_{\max}(1)=1.05\times10^{-3}$
across the evaluated
$(\tau_{\pi}^{\mathrm{nom}},t_{\mathrm{wait}})$ grid.
This maximum same-operating-point ratio indicates
that, under the nominal model, the amplitude-induced
rotation-angle error is at most
$1.05\times10^{-3}$ of the detuning-induced
rotation-axis error at the included operating points.
As the temperature-rise multiplier increases,
$R_{\max}(M)$ increases monotonically
(Fig.~\ref{fig:amplitude_detuning_comparison_si}).
The ratio reaches unity only at
$M_{\mathrm{cross}}\simeq9.60\times10^{2}$,
which requires an artificially amplified
temperature rise in the material-property branch.

The nominal pointwise comparison therefore establishes
a hierarchy between the two angular-error diagnostics,
with the detuning-induced rotation-axis error remaining
dominant.
This comparison does not determine their separate
contributions to the exact reference-relative
average gate infidelity.
The multiplier $M$ is a deterministic stress-test
parameter, not an estimate of experimental uncertainty
or a physically expected temperature excursion.

\section{Ensemble-averaged interpretation of Ramsey and Rabi
measurements}
\label{sec:si_ensemble_inhomogeneity}

This section explains how ensemble inhomogeneity affects the interpretation of the
Ramsey and Rabi measurements used in the main text. These considerations clarify how the
two measurements probe different aspects of the thermally perturbed ensemble response
without requiring a complete microscopic model.

\subsection{Definitions}
\label{subsec:si_definitions}

Let $\omega_{\mathrm{MW}}$ denote the applied microwave frequency and $\omega_i$ the
local resonance frequency of the $i$th NV center. The corresponding local angular
detuning is $\delta_i\equiv\omega_i-\omega_{\mathrm{MW}}$. Because the experiment probes
an ensemble, the measured signal is a weighted average over NV centers, $S=\sum_i w_i
S_i$, where $\sum_i w_i=1$ and $w_i$ represents the effective observation weight,
including optical contrast and readout sensitivity. The ensemble-averaged detuning and
the width of the detuning distribution are defined as
\begin{equation}
\bar{\delta} \equiv \sum_i w_i \delta_i ,
\qquad
\sigma_\delta^2 \equiv \sum_i w_i (\delta_i-\bar{\delta})^2 ,
\label{eq:si_ensemble_moments}
\end{equation}
respectively. The heat-induced change in the ensemble-center detuning is defined as
\begin{equation}
\Delta_{\mathrm{Ram}} \equiv \bar{\delta}_{\mathrm{hot}}-\bar{\delta}_{\mathrm{ref}} .
\label{eq:si_Delta_th_def}
\end{equation}
Under the shift-dominated approximation discussed below,
this ensemble-center shift is related to the fitted
cyclic-frequency shift by
$\Delta_{\mathrm{Ram}}\simeq2\pi\Delta f_{\mathrm{Ram}}$,
where $\Delta f_{\mathrm{Ram}}=
f_{\mathrm{Ram}}^{\mathrm{heat}}-f_{\mathrm{Ram}}^{\mathrm{ref}}$
is the fitted shift used in the main text.
Thus, $\Delta_{\mathrm{Ram}}$ characterizes the displacement
of the ensemble detuning distribution, whereas
$\sigma_\delta$ characterizes its width.

\subsection{Ramsey measurement}
\label{subsec:si_ramsey}

During the free-precession interval $\tau$, the $i$th NV center
accumulates a phase determined by its local detuning.
Under the quasi-static approximation, in which each
$\delta_i$ remains constant during the free-precession interval,
the ensemble-averaged complex Ramsey signal is
\begin{equation}
L(\tau)=\sum_i w_i e^{-i\delta_i \tau} .
\label{eq:si_ramsey_signal}
\end{equation}
Writing $\delta_i=\bar{\delta}+\epsilon_i$, where
$\epsilon_i=\delta_i-\bar{\delta}$ and
$\sum_i w_i\epsilon_i=0$, gives
\begin{equation}
L(\tau)=e^{-i\bar{\delta}\tau}
\sum_i w_i e^{-i\epsilon_i\tau}.
\label{eq:si_ramsey_factorized}
\end{equation}
Equation~\eqref{eq:si_ramsey_factorized} separates the Ramsey response
into a mean-detuning phase factor and a residual ensemble contribution.
The prefactor $e^{-i\bar{\delta}\tau}$ describes the phase evolution
associated with the ensemble-center detuning, whereas the second factor
captures the effects of deviations from this mean.
Because $\sum_i w_i\epsilon_i=0$, the leading correction to the second
factor is $-\sigma_\delta^2\tau^2/2$, which governs the initial
inhomogeneous contrast decay.
For asymmetric detuning distributions, the second factor can also
contribute to the Ramsey phase at higher order in $\tau$.
Thus, the ensemble-center detuning determines the leading-order
phase evolution, while the distribution width determines the
initial inhomogeneous contrast decay.

The effect of heating on this ensemble response can be described using
the normalized detuning distributions $\rho_{\mathrm{ref}}(\delta)$
and $\rho_{\mathrm{hot}}(\delta)$ before and after thermal loading,
respectively.
If heating primarily shifts the distribution without substantially
changing its shape, the distributions satisfy
$\rho_{\mathrm{hot}}(\delta)\simeq
\rho_{\mathrm{ref}}(\delta-\Delta_{\mathrm{Ram}})$.
The corresponding Ramsey signals then obey
$L_{\mathrm{hot}}(\tau)\simeq
e^{-i\Delta_{\mathrm{Ram}}\tau}L_{\mathrm{ref}}(\tau)$.
In this shift-dominated limit, the Ramsey fringe frequency shifts
by $\Delta_{\mathrm{Ram}}$, while the envelope remains unchanged
to leading order.
Changes in the observed envelope may instead indicate distribution
broadening or additional dephasing, implying that a rigid-shift
description alone may be insufficient.

\subsection{Rabi measurement}
\label{subsec:si_rabi}

For a driven two-level system, the local generalized Rabi frequency is
$\Omega_i=\sqrt{\Omega_{\mathrm{R}}^2+\delta_i^2}$, where $\Omega_{\mathrm{R}}$ is the
on-resonance Rabi angular frequency. Under idealized conditions, the local population
response is
\begin{equation}
P_i(t)=
\frac{\Omega_{\mathrm{R}}^2}{\Omega_{\mathrm{R}}^2+\delta_i^2}
\sin^2\!\left(\frac{\sqrt{\Omega_{\mathrm{R}}^2+\delta_i^2}}{2}t\right),
\label{eq:si_rabi_local}
\end{equation}
and the observed Rabi signal is the ensemble average, $P_{\mathrm{ens}}(t)=\sum_i w_i
P_i(t)$.

Unlike the Ramsey phase, the local generalized Rabi frequency depends
nonlinearly on detuning.
Consequently, the ensemble average combines oscillations with different
frequencies and amplitudes.
This superposition can produce reduced oscillation contrast, apparent decay,
or a shift in the fitted oscillation frequency, even when the shift in the
distribution center, $\Delta_{\mathrm{Ram}}$, is modest.
The fitted ensemble Rabi frequency therefore cannot, by itself,
determine $\bar{\delta}$ or $\Delta_{\mathrm{Ram}}$.
Instead, it is an effective parameter influenced by the detuning
distribution and the corresponding weights of the local oscillatory
components.
As these components dephase relative to one another, their relative
contributions to the observed oscillations can change over the
analysis window.

\subsection{Interpretation used in the main text}
\label{subsec:si_interpretation}

Ramsey measurements are used to extract the Ramsey-visible frequency shift,
$\Delta f_{\mathrm{Ram}}$, which approximates the ensemble-center shift
$\Delta_{\mathrm{Ram}}/(2\pi)$ under the shift-dominated approximation.
Changes in the Ramsey envelope are instead
interpreted as signatures of broadening and dephasing. Rabi measurements provide a
phenomenological diagnostic of heat-induced changes in the driven response, including
changes in apparent oscillation frequency, contrast, and decay. They are not used to
independently calibrate the intrinsic thermal detuning or the absolute numerical scale
of the model-estimated reference-relative infidelity.

Accordingly, the published 25-condition Ramsey dataset provides
the quantitative constraint on the effective-conductance model,
whereas the present Ramsey traces characterize the Ramsey-visible
frequency shifts and their fitting-window dependence outside the
calibration range.
Rabi measurements complement these analyses by characterizing
the recovery of the driven-spin response as the waiting time increases,
without providing an independent thermal-detuning calibration.

\section{Screening estimate for thermally induced strain}
\label{sec:si_strain}

Microwave-induced heating causes thermal expansion in both the BDD circuit and the
diamond lattice, potentially generating strain that couples to the NV-center crystal
field. Because neither a thermoelastic calculation nor a local stress measurement is
available for this device, the following analysis is an order-of-magnitude screening
estimate rather than a rigorous upper bound.

The free-expansion coefficients of BDD and diamond are similar near room
temperature.\cite{Brazhkin2006,Stoupin2011,Jacobson2019}
For this order-of-magnitude screening estimate, we use a coefficient
difference of approximately
$|\alpha_{\mathrm{BDD}}-\alpha_{\mathrm{diamond}}|
\sim 10^{-6}~\mathrm{K}^{-1}$.
The corresponding free-expansion mismatch scale is
\begin{equation}
\varepsilon_{\mathrm{mis}}
\sim
|\alpha_{\mathrm{BDD}}-\alpha_{\mathrm{diamond}}|\Delta T
\sim 10^{-6}(\Delta T/\mathrm{K}).
\label{eq:si_strain_mismatch}
\end{equation}
This mismatch scale does not determine the actual six-component
strain tensor at the NV layer, which also depends on mechanical
constraint, geometry, and the BDD--diamond interface.
In particular, Eq.~\eqref{eq:si_strain_mismatch} does not establish
the strain tensor's sign, orientation, or transfer factor.

NV spin--strain coupling is tensorial and cannot be fully represented by a single scalar
susceptibility. Direct spin--stress measurements and the complete symmetry-allowed
spin--strain Hamiltonian are reported by Barson
\textit{et al.} and Udvarhelyi \textit{et al.}, respectively.\cite{Barson2017,Udvarhelyi2018}
The largest individual strain-coupling coefficient tabulated by Udvarhelyi
\textit{et al.} is approximately
$h_{\max}=1.97\times10^{10}~\mathrm{Hz/strain}$.
Using this coefficient as a componentwise screening scale gives
\begin{equation}
|\Delta f_{\mathrm{strain}}|_{\mathrm{scale}}
\sim h_{\max}\varepsilon_{\mathrm{mis}}
\sim 20~\mathrm{kHz/K}\times\Delta T.
\label{eq:si_strain_shift}
\end{equation}
Because different strain components couple to different spin operators,
this componentwise estimate does not provide a tensor-norm bound
on the measured ODMR line shift.

For comparison, the direct zero-field-splitting temperature response used
throughout this work is
\begin{equation}
|\Delta f_{\mathrm{thermal}}|
=|\kappa_T|\Delta T
=74.2~\mathrm{kHz/K}\times\Delta T.
\label{eq:si_thermal_shift}
\end{equation}
The componentwise screening estimate gives a strain-to-direct-thermal
shift ratio of approximately 0.27.
For $\Delta T=1$--$10~\mathrm{K}$, the estimated strain-induced
and direct thermal shifts are approximately 20--200~kHz and
74--742~kHz, respectively.
Under these assumptions, the direct thermal response is larger
than the estimated strain-related scale.
However, this comparison neither establishes a quantitative
upper bound on the strain-induced shift nor demonstrates that
strain is negligible.
The numerical error maps omit strain and are therefore
conditional on this approximation.
A quantitative bound would require a device-specific
thermoelastic calculation or a local strain or stress
measurement combined with the full tensor Hamiltonian.

\section{Controlled BDD--Au model-substitution calculation}
\label{sec:si_bdd_au_comparison}

The controlled BDD--Au model substitution examines how specified
material-property changes affect the conditional control-design
predictions at the pulse-sequence timescale (Fig.~6).
For BDD, we use the power schedule defined in Sec.~S6.D,
including piecewise log--log interpolation and endpoint
extrapolation, together with the selected
$G_{\mathrm{eff}}(P,\tau_{\mathrm{heat}})$ surface.
The Au substitution retains the BDD port-acceptance fraction,
the fixed heat-capacity coordinate
$C_{\mathrm{th}}=1.93\times10^{-8}~\mathrm{J/K}$,
the electrical shunt capacitance
$C_{\mathrm{elec}}=1.89~\mathrm{pF}$,
the NV temperature coefficient, and the current-to-Rabi
conversion constant.
It substitutes the specified resistance, resistivity,
bulk thermal conductivity, and thermal diffusivity.
The retained $C_{\mathrm{th}}$ is not an estimate of the
heat capacity of a fabricated Au antenna.
This calculation does not represent a fabricated Au device
or directly compare the measured thermal performance
of BDD and Au antennas.

The reference resistance assigned to the same-geometry
Au substitution at 300~K is $R_{\mathrm{Au},300}=345(2.30\times10^{-8}/9.60\times10^{-6}) =0.827~\Omega$. The effective one-node conductance parameter for the Au substitution is prescribed as
\begin{equation}
G_{\mathrm{eff}}^{\mathrm{Au}}(P,\tau_{\mathrm{heat}})
=
G_{\mathrm{eff}}^{\mathrm{BDD}}(P,\tau_{\mathrm{heat}})
\frac{k_{\mathrm{Au}}}{k_{\mathrm{BDD}}}
\frac{D_{\mathrm{Au}}}{D_{\mathrm{BDD}}},
\label{eq:si_au_conductance_substitution}
\end{equation}
where $k$ denotes the room-temperature bulk thermal conductivity and $D$ denotes the
thermal diffusivity. For Au, we use the literature values
$k_{\mathrm{Au}}=317~\mathrm{W\,m^{-1}\,K^{-1}}$ and
$D_{\mathrm{Au}}=1.28\times10^{-4}~\mathrm{m^2/s}$ for bulk
wire.\cite{Abe2022GoldThermal} For BDD, we use the adopted room-temperature conductivity
$k_{\mathrm{BDD}}=700~\mathrm{W\,m^{-1}\,K^{-1}}$,\cite{Williams2018} while
$D_{\mathrm{BDD}}=3.91\times10^{-4}~\mathrm{m^2/s}$ is calculated from $D=k/(\rho c_p)$
using $\rho=3515~\mathrm{kg/m^3}$ and
$c_p=509~\mathrm{J\,kg^{-1}\,K^{-1}}$.\cite{Victor1962}

The product of the two property ratios in
Eq.~\eqref{eq:si_au_conductance_substitution}
is a heuristic, dimensionless scaling rule.
It is not derived from the one-node heat-transfer equation,
the conductivity and diffusivity ratios are not statistically
independent fitted parameters, and no Au data are fitted.
Accordingly, $G_{\mathrm{eff}}^{\mathrm{Au}}$ is a
controlled model parameter rather than a measured
conductance for an Au device.

To maintain the same nominal current under this substitution,
the measured BDD power schedule is scaled by the ratio of the
Au and BDD real antenna impedances at the 3.00~GHz
control frequency:
\begin{equation}
P_{\mathrm{in}}^{\mathrm{Au}}
(\tau_{\pi}^{\mathrm{nom}})
=
P_{\mathrm{in}}^{\mathrm{BDD}}
(\tau_{\pi}^{\mathrm{nom}})
\frac{
\operatorname{Re}Z_{\mathrm{ant,Au}}(T_0,2\pi\times3.00~\mathrm{GHz})
}{
\operatorname{Re}Z_{\mathrm{ant,BDD}}(T_0,2\pi\times3.00~\mathrm{GHz})
}.
\end{equation}
The fixed electrical model gives $\operatorname{Re}Z_{\mathrm{ant,BDD}}=2.27~\Omega$ and
$\operatorname{Re}Z_{\mathrm{ant,Au}}=0.807~\Omega$ at $T_0$ and 3.00~GHz. For the
representative 200~ns condition, the resulting Au input power is
$0.0917~\mathrm{W}\times(0.807/2.27)=0.0326~\mathrm{W}$.

\begin{table*}[!tbp]
\centering
\caption{Parameters for the controlled model substitution and representative 200~ns
conditional outputs.}

\AltText{Table comparing BDD with a controlled Au model substitution. The table lists
resistance, resistivity, fixed shunt capacitance, radio-frequency real impedance,
effective conductance, input power, and derived thermal timescale. Au values are
conditional model parameters, not measured device performance.}
\label{tab:si_bdd_au_parameters}
\begin{tabular}{lcc}
\hline
Quantity & BDD & Au substitution \\
\hline
$T_{\mathrm{ref}}$ (K) & 300 & 300 \\
$R_{\mathrm{ref}}$ ($\Omega$) & 345 & 0.827 \\
$\rho_{\mathrm{ref}}$ ($\Omega$ m) &
$9.60\times10^{-6}$ & $2.30\times10^{-8}$ \\
$C_{\mathrm{elec}}$, fixed electrical shunt-capacitance coordinate (pF) & 1.89 & 1.89 \\
$\operatorname{Re}Z_{\mathrm{ant}}(T_0,3.00~\mathrm{GHz})$ ($\Omega$) & 2.27 & 0.807 \\
$k$, bulk thermal conductivity used in substitution (W m$^{-1}$ K$^{-1}$) & 700 & 317 \\
$G_0$, effective one-node conductance parameter (W/K) & 0.109 & 0.0161 \\
$P_{\mathrm{in}}$ at 200 ns & 0.0917 W & 32.6 mW \\
$G_{\mathrm{eff}}$, effective one-node conductance parameter at 200 ns (W/K) & 0.454 & 0.0673 \\
$\tau_{\mathrm{th}}=C_{\mathrm{th}}/G_{\mathrm{eff}}$ at 200 ns ($\mu$s) & 0.0424 & 0.286 \\
\hline
\end{tabular}
\end{table*}

Under the specified substitution rules, the BDD and Au
models yield different reference-relative control-error
predictions across the common grid.
Each grid point is evaluated using the full one-node
thermal transient and exact time-ordered control propagators,
with the substitution parameters and representative
200~ns outputs summarized in
Table~\ref{tab:si_bdd_au_parameters}.
For BDD, the exact infidelity ranges from numerical zero
to $6.922\times10^{-4}\%$, and the strict $10^{-4}\%$
nominal-model crossing reaches 0.1068~$\mu$s.
For the Au substitution, the exact infidelity ranges
from numerical zero to $3.006\times10^{-3}\%$,
and the corresponding $10^{-4}\%$ target crossing
reaches 1.27~$\mu$s on the same grid.
These differences demonstrate that the controlled
parameter substitution produces distinguishable
control-design predictions.

These conditional predictions do not establish
a universal material ranking.
Evaluating a fabricated metal antenna would require
independent measurements of its scattering parameters,
accepted-power partition, heat-capacity scale, geometry,
and local thermal coupling.
The controlled substitution therefore represents
neither an Au calibration nor a measurement-based
comparison of BDD and Au thermal performance.

\section{Generality and extensibility of the framework}
\label{sec:si_generality}

The proposed diagnostic framework links input microwave power
to NV spin-control error through circuit-level accepted power,
an effective thermal response, and the resulting NV resonance shift.
The evaluation sequence is
\begin{equation}
\begin{aligned}
P_{\mathrm{in}}&\xrightarrow{(1)}P_{\mathrm{acc}}
\xrightarrow{(2)}\Delta T(t)\\
&\xrightarrow{(3)}\Delta f_{\mathrm{NV}}(t)
\xrightarrow{(4)}\mathrm{control\ error}.
\end{aligned}
\label{eq:model_flow_generalization}
\end{equation}
This causal structure can be retained across different devices,
although the coefficients and response functions governing
each mapping are generally device-specific.
Extending the framework therefore requires recalibrating
the effective parameters for each mapping and, where necessary,
expanding the state variables and input channels rather than
fundamentally changing the formal structure.

Mapping (1) relates input power to accepted power. In this work, the system is treated
as a one-port device, and $P_{\mathrm{acc}}$ is defined using the reflection coefficient
$\Gamma(\omega)$, equivalently $S_{11}(\omega)$. In a multiport system, some incident
power may be transmitted to other ports, so $S_{11}$ alone is insufficient. Reflection,
transmission, and dissipation must instead be accounted for using the full scattering
matrix, including terms such as $S_{21}$. The relationship between the input channels
and accepted power must therefore be reformulated first when extending the model to
multiport systems.

Mapping (2) relates circuit-level accepted power to the
NV-relevant effective temperature coordinate $\Delta T(t)$
within the one-node reduced-order model.
Although $P_{\mathrm{acc}}$ characterizes the overall
power accepted by the circuit, it does not directly
determine local heat generation near the NV center.
Some of the accepted power may be radiated or dissipated
elsewhere in the circuit, while generated heat can also
be conducted into the substrate.
In the present work, these processes are represented
effectively through the experimentally observed
resonance-shift response.
Consequently, mapping (2) is particularly sensitive
to device-specific properties when applied to
different antenna geometries or multiport systems.

If a single representative timescale cannot adequately
describe this effective thermal response, mapping (2)
can be extended beyond a single-time-constant approximation.
A multitime-constant representation using thermal amplitudes
$a_j^{(\mathrm{th})}$ and time constants
$\tau_j^{(\mathrm{th})}$ can account for multiple
heat-flow pathways and sharply pulsed driving conditions.

Mapping (3) converts the temperature change into an NV resonance-frequency shift through
the coefficient $\partial f_{\mathrm{NV}}/\partial T$. This mapping requires the
temperature sensitivity of the relevant spin transition to be defined and experimentally
calibrated. Its structure remains applicable to other NV systems and to different
magnetic-field and driving conditions.

Mapping (4) relates the resonance-frequency shift to control error. In this work,
control error is calculated using the effective Hamiltonian and time-ordered propagator,
with the calibrated Rabi drive strength $\Omega_{\mathrm{R}}(P_{\mathrm{in}})$. This
drive-strength relationship must be recalibrated for different antenna structures. For
ensemble measurements, the inhomogeneous width $\sigma_\delta$ and $T_2^*$ also
contribute to the response. When spatial inhomogeneity is non-negligible, the control
model should account for both the mean detuning shift and the time-dependent width of
the detuning distribution.

For multiport systems, mappings (1) and (2) require particular attention. The input is
described by multiple port-dependent channels rather than a single $P_{\mathrm{in}}$,
and effects represented here by one effective response—including interface thermal
resistance and asymmetric heat-flow pathways—may need to be treated explicitly as port-
and device-dependent contributions. For multiport devices with different materials, film
thicknesses, bonding conditions, or support structures, the effective thermal response
and thermal crosstalk associated with each port must be recalibrated using the local
spin response.

Overall, the model is not intended to serve as a universal thermal simulator or to
establish a certified operating boundary. Instead, by explicitly defining mappings
(1)--(4), it provides a transferable evaluation framework and engineering guideline for
NV-based on-chip microwave systems. Recalibrating the effective parameters associated
with each mapping allows the thermal-error design-map approach developed here to be
extended to different antenna geometries, multitime-constant thermal responses, ensemble
inhomogeneity, and multiport driving configurations.


\clearpage
\bibliography{references}
\end{document}